\documentclass{article}

\usepackage{arxiv}

\usepackage[utf8]{inputenc} 
\usepackage[T1]{fontenc}    
\usepackage{hyperref}       
\usepackage{url}            
\usepackage{booktabs}       
\usepackage{amsfonts}       
\usepackage{nicefrac}       
\usepackage{microtype}      
\usepackage{amsmath}
\usepackage{cleveref}       
\usepackage{graphicx}
\usepackage{natbib}
\usepackage{doi}

\title{A Multi-Axis Out-of-Distribution Benchmark for Protein Understanding Tasks}

\author{
  \textbf{Mingqing Wang}$^{1,4*}$\quad
  \textbf{Haomin Wu}$^{2,*}$\quad
  \textbf{Yaxin Xu}$^{2}$\quad
  \textbf{Shuang Ge}$^{1}$ \\[3pt]
  \textbf{Athanasios V. Vasilakos}$^{3}$\quad
  \textbf{Yonghong He}$^{1}$\quad
  \textbf{Zhixiang Ren}$^{4,\dagger}$ \\[5pt]
  $^{1}$Shenzhen International Graduate School, Tsinghua University, Shenzhen, China \\
  $^{2}$Southern University of Science and Technology, Shenzhen, China \\
  $^{3}$CAIR, University of Agder, Grimstad, Norway \\
  $^{4}$Shanghai Smart Logic Technology Co., Ltd., Shanghai, China \\[3pt]
  {\small $^{*}$Equal contribution \quad $^{\dagger}$Corresponding author}
}

\renewcommand{\shorttitle}{\textit{arXiv} Template}

\hypersetup{
pdftitle={A template for the arxiv style},
pdfsubject={q-bio.NC, q-bio.QM},
pdfauthor={David S.~Hippocampus, Elias D.~Striatum},
pdfkeywords={First keyword, Second keyword, More},
}

\begin{document}
\maketitle

\begin{abstract}
Protein representation learning has advanced rapidly, driven by large-scale language models and structure encoders. 
However, most existing benchmarks evaluate models under independent and identically distributed (IID) settings or rely on a single out-of-distribution (OOD) axis, such as sequence identity.
In real-world applications, test proteins frequently diverge from the training distribution along multiple biological dimensions---sequence, structure and function---yet current benchmarks do not systematically measure model robustness under these diverse shifts.
To address this gap, we introduce \textbf{POOR} (\textbf{P}rotein \textbf{O}ut-\textbf{O}f-distribution \textbf{R}obustness), a robust OOD benchmark for protein understanding that spans 10 protein tasks, each annotated with 24--28 OOD scenario flags covering sequence/evolutionary OOD, structural OOD, and functional OOD.
We further propose \textbf{ProDPR} (\textbf{Pro}tein \textbf{D}istributional \textbf{P}erformance \textbf{R}etention), a unified OOD evaluation metric that enables comparison of model generalization difficulty across both single-axis OOD scenarios and their high-dimensional combinations.
Using this framework, we systematically benchmark protein language models across different scales, structure-aware models, graph neural networks, and different fine-tuning regimes. 
We find that stronger in-distribution performance does not necessarily imply greater OOD robustness: model scale and structural inductive bias confer distinct, shift-dependent advantages, while fused multi-axis shifts expose substantially larger failures than conventional single-axis evaluation.
Code and data are available at \url{https://github.com/grizzledtroubadour/poor_benchmark}.
\end{abstract}

\keywords{Protein function prediction \and Out-of-distribution generalization \and Data processing}

\section{Introduction}

Proteins are central to nearly all biological processes, and accurately predicting their structures, functions, interactions, and biophysical properties remains a fundamental goal in computational biology~\citep{alberts2015molecular,branden1999introduction}. 
Recent advances in protein representation learning have substantially improved predictive performance across a wide range of downstream tasks. 
Large protein language models, such as ESM-2~\citep{lin2023evolutionary}, ProtTrans~\citep{elnaggar2022prottrans}, and ProtGPT2~\citep{ferruz2022protgpt2}, learn rich evolutionary representations from large-scale sequence corpora, while structure-based and multimodal models, such as GearNet~\citep{zhang2023protein}, SaProt~\citep{su2024saprot}, and ESM-3~\citep{hayes2025simulating}, further incorporate three-dimensional or multimodal protein information. 
These advances have led to strong performance on standard benchmarks for protein structure, function, interactions, and molecular properties.

Despite this progress, an important question remains: \emph{how reliably do these models generalize when test proteins differ substantially from those encountered during training?} 
Real-world protein prediction is inherently non-IID. A model trained primarily on well-characterized proteins may be required to annotate a newly sequenced protein with no close homologs, recognize the function of a structurally novel protein, or make predictions for unusually long, disordered, or functionally rare proteins. 
Existing evaluation protocols often characterize generalization using either conventional dataset splits or a single predefined notion of novelty, such as sequence identity, family membership, or temporal separation~\citep{xu2019distance,zhou2019cafa}. 
While such protocols provide valuable measurements of specific forms of extrapolation, they capture only a partial view of the distribution shifts encountered in protein modeling.

\begin{figure}[t]
    \centering
    \includegraphics[width=\linewidth]{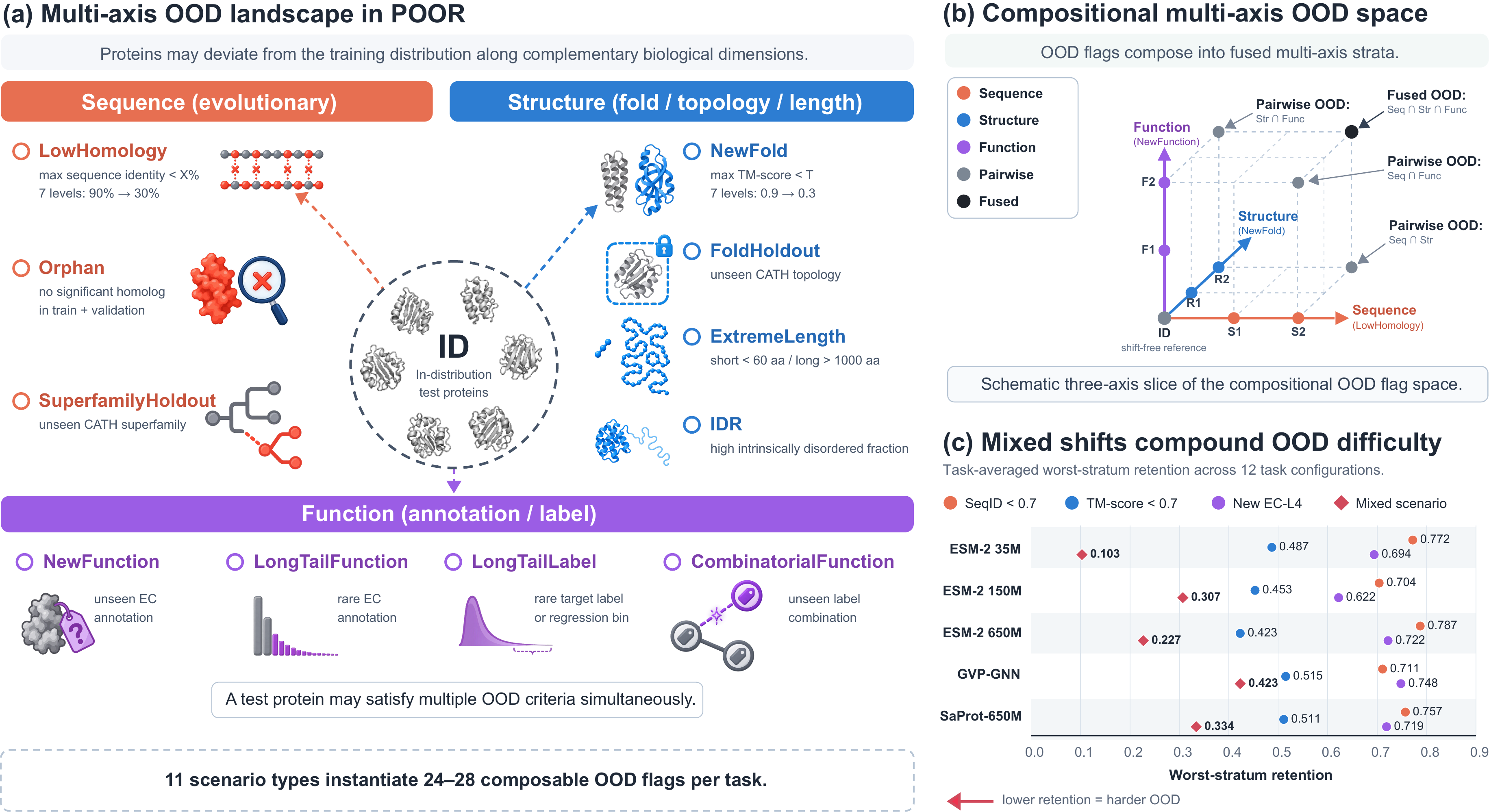}
    \caption{\textbf{Overview of the POOR benchmark.} (a) POOR characterizes 11 OOD scenario types across three complementary biological dimensions—sequence, structure, and function—while allowing a test protein to satisfy multiple OOD criteria. (b) Single-axis shifts can be composed into pairwise and multi-axis fused OOD scenarios with graded severity. (c) Task-averaged worst-stratum retention across the twelve task configurations shows that fused distribution shifts compound generalization difficulty far beyond the hardest single axis, for protein language models and graph neural networks alike.}
    \label{fig:overview}
\end{figure}

A more faithful evaluation therefore requires a \textbf{multi-axis perspective on protein OOD generalization}. 
We characterize protein distribution shift along three biologically distinct axes. 
\textbf{Sequence/evolutionary OOD} captures increasing evolutionary distance from the training distribution, ranging from reduced sequence identity to the absence of detectable homologs and held-out evolutionary families. 
\textbf{Structural OOD} captures novelty in protein geometry and structural organization, including low structural similarity, unseen folds, extreme sequence lengths, and intrinsically disordered proteins. 
\textbf{Functional OOD} captures shifts in annotation and functional space, including unseen enzyme functions, rare labels, and previously unobserved label combinations. 
Importantly, these axes are neither equivalent nor mutually exclusive: sequence similarity does not uniquely determine structural or functional similarity, and a single protein may simultaneously exhibit novelty along multiple biological dimensions. 
Consequently, evaluating each shift in isolation may substantially underestimate the difficulty of realistic OOD generalization. 
Figure~\ref{fig:overview} illustrates this multi-axis view and how POOR evaluates both individual and intersecting distribution shifts.

In this work, we present \textbf{POOR}, a comprehensive benchmark for evaluating OOD generalization across \textbf{10 protein understanding tasks}, spanning protein structure, function, interactions, binding, and physicochemical properties. 
For each task, POOR annotates test examples with \textbf{24--28 biologically grounded OOD scenario flags} spanning sequence/evolutionary, structural, and functional shifts. 
Crucially, these scenarios are represented as non-exclusive flags rather than mutually exclusive test partitions, so the same protein can exhibit multiple forms of novelty simultaneously. 
This design enables POOR to evaluate not only isolated OOD factors but also their naturally intersecting, high-dimensional combinations.

Beyond benchmark construction, we introduce \textbf{ProDPR}, a unified metric for quantifying OOD robustness across heterogeneous protein tasks and distribution shifts. ProDPR measures the predictive utility retained under a given OOD shift relative to a shift-free (in-distribution) reference, enabling consistent comparison across both individual OOD axes and their high-dimensional combinations. 
Building on POOR and ProDPR, we systematically evaluate protein language models across different scales, structure-aware models, graph neural networks, and different fine-tuning regimes to characterize how model capacity, input modality, and architectural inductive biases affect OOD generalization. 
Our experiments reveal that stronger in-distribution performance does not necessarily translate into greater OOD robustness: model scaling improves retention monotonically within the ESM-2 family (adapter), while structural inductive biases prevail on structure- and interaction-centric tasks. 
More importantly, OOD factors frequently interact rather than act independently, with fused multi-axis shifts causing substantially greater performance degradation than their corresponding individual shifts. 
Together, these results reveal robustness trade-offs that are largely obscured by conventional IID or single-axis evaluation, establishing POOR and ProDPR as a unified framework for benchmarking, diagnosing, and ultimately improving the OOD generalization of protein models.

\section{Related Work}
\label{sec:related}

\subsection*{Protein benchmarks and datasets}

Protein benchmarks have played a central role in representation learning.
TAPE~\citep{rao2019tape} introduced a transfer-learning suite spanning multiple sequence-level tasks, while PEER~\citep{xu2022peer} expanded evaluation to a broader collection of protein understanding problems, largely under random IID splits.
FLIP~\citep{dallago2021flip} and ProteinGym~\citep{notin2023proteingym} focus on mutation effects and fitness landscapes, whereas ATOM3D~\citep{townshend2021atom3d}, ProteinShake~\citep{kucera2023proteinshake}, and ProteinWorkshop~\citep{jamasb2024proteinworkshop} extend benchmarking to structure-based tasks.
Although some of these suites provide biologically motivated or similarity-aware splits for selected tasks, their non-IID protocols remain task-specific and are not designed for systematic comparison across OOD conditions.

Individual tasks are further supported by specialized resources.
Structural classification and remote homology rely on SCOP/SCOPe~\citep{murzin1995scop,fox2014scope} and CATH~\citep{sillitoe2021cath}; function annotation is organized around Gene Ontology and CAFA~\citep{ashburner2000go,radivojac2013cafa,zhou2019cafa}; protein--ligand prediction commonly uses PDBbind~\citep{wang2004pdbbind}; protein--protein interaction and interface modeling use resources such as SKEMPI and PINDER~\citep{moal2012skempi,kovtun2024pinder}; and enzyme-property prediction builds on BRENDA and derived datasets such as TurNuP and CatPred-DB~\citep{chang2021brenda,kroll2023turnup,boorla2025catpred}.
These resources define the tasks and label spaces underlying POOR, but their evaluation protocols are typically based on random splits or a single task-specific non-IID split.
POOR instead re-organizes established tasks under explicit, graded, and composable OOD scenarios.

\subsection*{OOD evaluation in protein modeling}

OOD evaluation has increasingly appeared in protein understanding, but existing protocols are usually developed for individual tasks.
Homology-aware splits are used in function prediction~\citep{gligorijevic2021deepfri,yu2023clean}, enzyme modeling~\citep{kroll2023turnup,boorla2025catpred}, and interaction prediction~\citep{bernett2024cracking}; remote-homology benchmarks use SCOP/CATH hierarchy holdouts~\citep{hou2018deepsf,rao2019tape}; mutation-effect benchmarks extrapolate across mutational regimes~\citep{dallago2021flip,hsu2022fitness}; and interaction models adopt cold-target or both-cold settings~\citep{pahikkala2015toward,huang2021therapeutics}.
These studies consistently show that IID evaluation can overestimate generalization, but their OOD definitions are typically binary, threshold-based, and task-dependent.

Existing protocols can be broadly grouped into three biological OOD dimensions.
\textbf{Sequence and evolutionary OOD} is most commonly defined through sequence-identity thresholds, homology-aware partitioning, or family/superfamily holdouts~\citep{gligorijevic2021deepfri,nallapareddy2023cathe,teufel2023graphpart,hou2018deepsf}.
Protein language models also exhibit substantial degradation at low sequence identity~\citep{kabir2023comparative}, while SPECTRA~\citep{ektefaie2024evaluating} evaluates generalization continuously over train--test sequence overlap.
\textbf{Structural OOD} evaluates generalization to novel folds or geometries, commonly through CATH topology holdouts or structural-similarity filtering in inverse folding and related tasks~\citep{ingraham2019generative,dauparas2022robust,hsu2022inverse,zhang2023spin}.
Fold-level structural holdouts have likewise been used to evaluate function prediction~\citep{gligorijevic2021deepfri}.
\textbf{Functional OOD} captures novelty in annotations, labels, or interaction partners.
CAFA evaluates proteins with limited prior knowledge~\citep{radivojac2013cafa}, zero-shot function prediction considers GO terms unseen during training~\citep{kulmanov2022deepgozero,kulmanov2024protein}, and interaction models use cold-partner settings to test unseen proteins or compounds~\citep{pahikkala2015toward,huang2021therapeutics}.
Other forms of distribution shift include temporal evaluation, as used in CAFA and time-based docking or binding benchmarks~\citep{zhou2019cafa,stark2022equibind,buttenschoen2024posebusters}.
Related efforts such as DrugOOD~\citep{ji2023drugood} and PLINDER~\citep{durairaj2024plinder} introduce stronger OOD or leakage-control protocols for molecular affinity and protein--ligand docking, but remain centered on specific task families.

Overall, existing protein OOD evaluations are largely single-task and single-axis, with heterogeneous definitions that are difficult to compare or compose.
Real test proteins, however, can simultaneously deviate from the training distribution in sequence, structure, and function.
POOR addresses this gap by defining graded and composable OOD scenarios across ten protein understanding tasks, while ProDPR provides a unified measure of robustness under both individual and fused distribution shifts.

\section{The POOR Benchmark}
\label{sec:benchmark}

\subsection{Task Definitions and Data Sources}

POOR comprises ten protein understanding tasks spanning three prediction paradigms---protein-level classification, protein-level regression, and per-residue prediction. The protein function annotation task is distributed over three independent datasets covering the molecular function (GO-MF), cellular component (GO-CC), and biological process (GO-BP) aspects of the Gene Ontology~\citep{ashburner2000go}, yielding twelve task configurations in total. Every sample pairs an amino-acid sequence with a 3D structure file, so that sequence-based and structure-based models are evaluated on identical splits. Table~\ref{tab:task_overview} defines the prediction unit, input, output, and data source of each task; Table~\ref{tab:dataset_scale} (Appendix~\ref{app:dataset_statistics}) reports split sizes and sequence-length profiles, and Table~\ref{tab:structure_source} details the provenance of the associated structures (experimental versus AlphaFold-predicted~\citep{varadi2022alphafolddb}).

\begin{table}[ht]
\centering
\footnotesize
\setlength{\tabcolsep}{3pt}
\caption{\textbf{Task definitions and data sources.} Level is the prediction granularity. All samples pair an amino-acid sequence with a structure file (experimental PDB structures unless noted as AlphaFold/AF). Label counts refer to the training label space; GO class counts are given for the MF/CC/BP datasets respectively. Split sizes and value ranges are reported in Table~\ref{tab:dataset_scale}.}
\label{tab:task_overview}
\resizebox{\textwidth}{!}{%
\begin{tabular}{llp{3.0cm}p{3.4cm}p{4.6cm}}
\hline
Task & Level & Input & Output (labels) & Data source (structures) \\
\hline
Fold & domain & sequence + structure & CATH class--architecture--topology (1,163 classes) & CATH v4.4 S95~\citep{sillitoe2021cath} (PDB~\citep{berman2000pdb}, exp.) \\
EC & chain & sequence + structure & EC number (level 3), multi-label (260 classes) & SIFTS~\citep{dana2019sifts}--UniProt~\citep{uniprot2023} (PDB, exp.) \\
GO-MF/CC/BP & chain & sequence + structure & GO terms, multi-label (447/264/884 classes) & SIFTS--UniProt (PDB, exp.) \\
PPI & pair & sequence + structure of both chains & binary interaction & PINDER 2024-02~\citep{kovtun2024pinder} (apo exp.\ / AlphaFold monomers) \\
PPIS & residue & sequence + structure & binary interface label & DIPS-Plus~\citep{morehead2023dips} (PDB, exp.) \\
SSP & residue & sequence + structure & DSSP 8-state (+3-state)~\citep{kabsch1983dssp} & RCSB PDB, X-ray $\le 2.5$\,\AA\ (exp.) \\
Kcat & protein & seq.\ + struct.\ + reactant SMILES/ECFP4 & $\log_{10} k_{cat}$ & CatPred-DB~\citep{boorla2025catpred} (BRENDA~\citep{chang2021brenda}/SABIO-RK~\citep{wittig2012sabio}; AlphaFold v6) \\
pH & chain & sequence + structure & optimal pH & EnzyBase12k~\citep{enzybase2025} (AF train/val, PDB test) \\
LBA & complex & (multi-chain) struct.\ + ligand SMILES/ECFP4 & $\mathrm{pK}=-\log_{10}K$ ($K_d$/$K_i$) & PDBbind v2020.R1~\citep{wang2004pdbbind} (exp.) \\
LBS & residue & chain struct.\ + ligand SMILES/ECFP4 & binary binding-site label & RCSB PDB mirror (exp.) \\
\hline
\end{tabular}%
}
\end{table}

Several task definitions warrant emphasis. EC and GO are both chain-level multi-label annotation problems derived from SIFTS residue-level PDB--UniProt mappings, with one representative chain retained per UniProt entry; EC labels are truncated at hierarchical level 3 to avoid parent--child leakage along the EC hierarchy. For LBS, a residue is labeled as binding if it lies within 4.5\,\AA\ of any ligand heavy atom, and each chain--ligand pair constitutes one sample. For PPI, each chain is represented by its unbound (monomer) structure, preferring experimental apo structures, then AlphaFold models, with holo monomers as a last resort. For PPIS, the interface labels of the same chain observed across multiple complexes are unioned into a single chain-centric sample. For SSP, only high-quality X-ray chains (resolution $\le 2.5$\,\AA, R-free $\le 0.25$) are retained to ensure reliable hydrogen-bond-based DSSP assignments. For pH, training and validation structures are AlphaFold models while test structures are predominantly experimental, making this split simultaneously a provenance-shift evaluation (Table~\ref{tab:structure_source}).

All tasks are built with a common three-stage protocol---curation and quality control, redundancy reduction, and task-specific splitting with explicit leakage guards; the per-task split rules, anti-leakage guards, and quality-control checks are summarized in Appendix~\ref{app:split_protocol} (Table~\ref{tab:split_protocol}).

\subsection{OOD Scenario Design}

POOR evaluates robustness along three families of distributional shifts: sequence/evolutionary novelty, structural novelty, and functional novelty. Each test protein is annotated with one boolean flag per scenario and may belong to several scenarios simultaneously, enabling the fused multi-axis evaluation formalized in Section~\ref{ssec:metric}. Unless stated otherwise, similarity-based scenarios compare each test protein against the union of the training and validation sets, and continuous axes are instantiated at up to seven graded thresholds so that performance can be tracked as a function of shift severity. Table~\ref{tab:ood_scenarios} defines every scenario; Table~\ref{tab:ood_coverage} (Appendix~\ref{app:dataset_statistics}) reports its per-task coverage, and pairwise orthogonality of the axes is verified in Section~\ref{ssec:statistics}.

\begin{table}[ht]
\centering
\footnotesize
\setlength{\tabcolsep}{3pt}
\caption{\textbf{OOD scenario definitions.} All scenarios are boolean flags annotated on the test set; similarity-based criteria are computed against the union of the train and validation splits, and holdout criteria against the training annotation space. Each task carries 24--28 scenario flags in total. $^{\dagger}$ExtremeLong is not defined for Fold (CATH domains are length-bounded); both length axes are defined for all other tasks.}
\label{tab:ood_scenarios}
\resizebox{\textwidth}{!}{%
\begin{tabular}{llp{5.4cm}p{3.0cm}p{3.4cm}}
\hline
Family & Scenario & Criterion (test sample vs.\ train+val) & Tool & Thresholds / tasks \\
\hline
Sequence/evol. & LowHomology & max sequence identity below $X\%$ & MMseqs2~\citep{steinegger2017mmseqs2} (easy-search) & $X{=}90{\rightarrow}30$, step 10; all tasks \\
& Orphan & no significant hit (e-value $>10^{-3}$ or none) & MMseqs2 (easy-search) & all tasks \\
& SuperfamilyHoldout & CATH superfamily (C.A.T.H) absent from training & CATH v4.4 + TED~\citep{sillitoe2021cath} & all tasks \\
\hline
Structural & NewFold & max TM-score below $T$ (symmetric mean for LBA) & Foldseek~\citep{vankempen2024foldseek} (easy-search) & $T{=}0.9{\rightarrow}0.3$, step 0.1; all tasks \\
& FoldHoldout & CATH topology (C.A.T) absent from training & CATH v4.4 + TED domain annotation & all except Fold \\
& ExtremeShort/Long & sequence length $<60$ / $>1000$ aa & length statistics & all tasks$^{\dagger}$ \\
& IDR & residues in long disordered regions $>30\%$ ($>10\%$ for pH, LBA) & metapredict v3~\citep{emenecker2021metapredict}; flDPnn~\citep{hu2021fldpnn} (PPIS) & all tasks \\
\hline
Functional & NewEC & \emph{all} EC numbers of the protein (level L4/L3) unseen in training (all-not-in); for Fold, EC7 (L1) carriers are reserved to test before splitting & SIFTS/UniProt EC annotation & L4: all except Fold; L3: all except Fold, EC; L1 prior: Fold (336 domains) \\
& LongTailFunction & \emph{all} EC numbers (L3/L4) rare in training (frequency $\le 5$ / $\le 10$, including 0) & EC frequency statistics & all tasks (L3 except EC) \\
& Combinatorial Function & label pair never co-occurs in train+val & label-pair statistics & EC, GO-MF/CC/BP \\
& LongTail (label) & the task's \emph{own predicted label} rare in training; for regression tasks, the label value falls in a bin with $\le 50$ / $\le 100$ training samples & label-frequency / value-histogram statistics & Fold, EC, GO, LBS, PPIS, SSP; bins: kcat, pH, LBA \\
\hline
\end{tabular}%
}
\end{table}

The three families capture complementary notions of novelty. Sequence/evolutionary scenarios form a seven-rung ladder from near-duplicates to remote homology, terminating at \emph{Orphan} proteins with no detectable homolog in the training set, together with discrete holdouts of entire CATH superfamilies---the homology level of the CATH hierarchy. Structural scenarios combine a continuous ladder---TM-score $<0.5$ is the canonical boundary between similar and distinct folds---with discrete holdouts of entire CATH topologies, annotated on every task through CATH+TED domain assignments, and further isolate proteins with extreme lengths or high disorder content, properties that are common in nature but underrepresented in standard datasets. Functional scenarios test whether models learn mechanistic principles rather than label statistics: unseen EC numbers under all-not-in semantics at levels L4/L3 (for Fold, whose own labels are structural, all domains carrying the first-level class EC7 translocases are instead reserved to test before splitting as a pre-split NewEC prior), long-tailed labels under task-specific rarity definitions (low-frequency EC classes and GO terms, rare CATH topologies, underpopulated value bins for the regression tasks, binding-site or interface residue ratios below 1\% and 5\%, and chains enriched in rare secondary-structure states), and unseen label combinations that require compositional rather than memorized label co-occurrence.

\paragraph{Scenario semantics.} The \emph{Default} flag marks test samples produced by the normal split process, and the \emph{InD} flag marks the purest in-distribution subset---Default samples carrying no OOD flag on any axis. For most tasks (Kcat, pH, EC/GO, LBS, PPIS), extreme-length proteins are set aside before splitting and appended to the test set with $\mathrm{Default}=\mathrm{False}$; their flags on all remaining axes are left uncomputed (NaN), so that length shifts are evaluated in isolation rather than confounded with sequence or structural novelty. 
Four tasks deviate deliberately: Fold and LBA, whose training pools retain length extremes, flag them in place within the Default pool, while SSP and PPI relocate only extreme-long chains/pairs (either chain $>1000$ aa) to the non-Default pool and let extreme-short chains follow the normal split into train/validation/test, flagged in place. 
Scenarios that do not apply to a task (e.g., FoldHoldout for Fold, whose label is itself the topology, or ExtremeLong for Fold, whose CATH domains are length-bounded) are omitted; every task still carries 24--28 scenario flags spanning these families. For time-split tasks (EC/GO, LBS, PPI, SSP), the test set is a strict temporal holdout by construction, so even the Default subset measures a mild temporal shift.

\subsection{Dataset Statistics and Quality Validation}
\label{ssec:statistics}

\begin{figure}[ht]
    \centering
    \begin{minipage}[t]{0.48\textwidth}
        \centering
        \includegraphics[width=\linewidth]{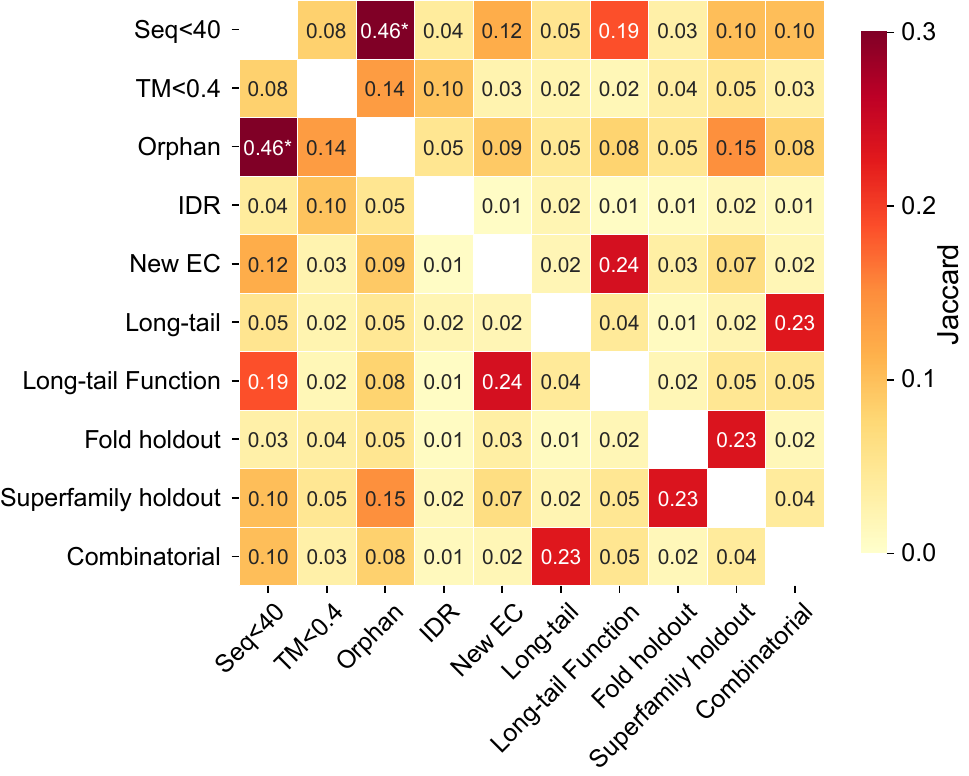}
        \small (a)
    \end{minipage}
    \hfill
    \begin{minipage}[t]{0.48\textwidth}
        \centering
        \includegraphics[width=\linewidth]{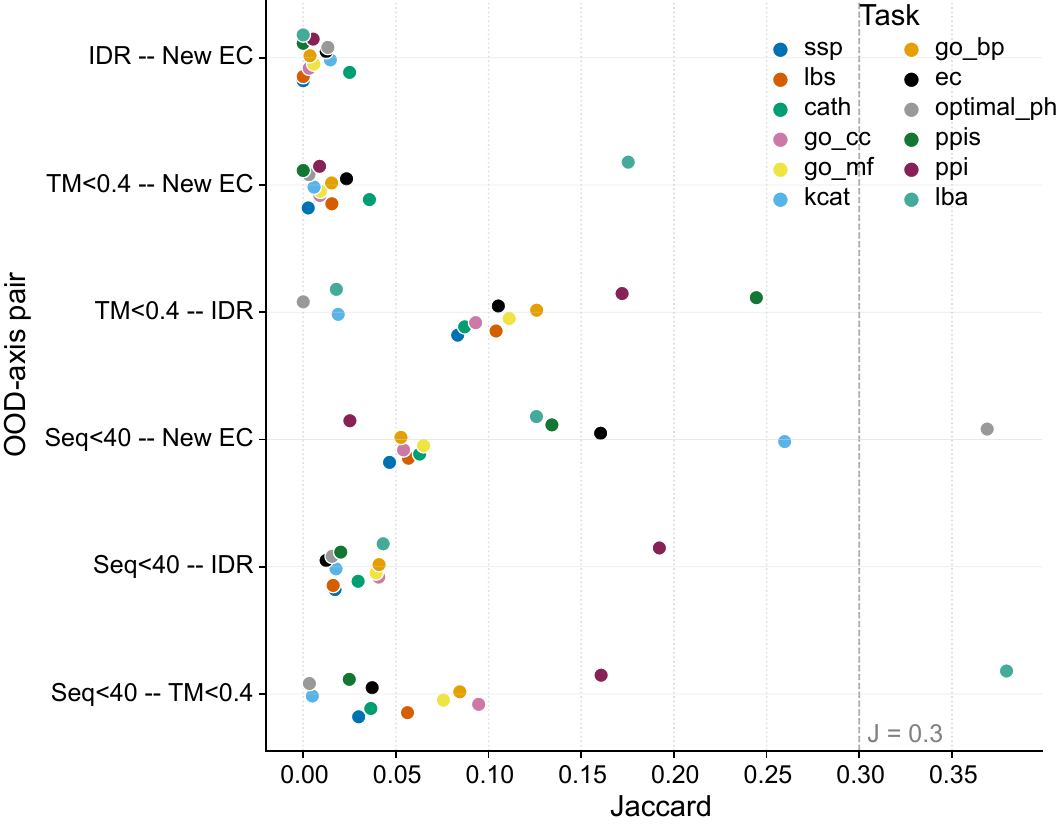}
        \small (b)
    \end{minipage}
    \caption{\textbf{OOD-axis orthogonality analysis.} 
    (a) Cross-task average Jaccard matrix over ten representative axes. The highest off-diagonal value occurs between Seq$<$40 and Orphan (0.46; marked with $^{*}$ because it exceeds the 0.3 color-scale maximum), an inherent subset relation---Orphan proteins are by construction a limiting subset of the low-identity set; the next-highest values are NewEC--Long-tail EC-level (0.24), Fold holdout--Superfamily holdout (0.23), and Long-tail label-frequency--Combinatorial (0.23), while all pairs involving TM$<$0.4 stay at or below 0.14 and all IDR-involving pairs remain at or below 0.10. 
    (b) Per-task Jaccard for the six pairwise combinations of Seq$<$40, TM$<$0.4, IDR, and NewEC. The largest single values are Seq$<$40--TM$<$0.4 on LBA (0.38) and Seq$<$40--NewEC on pH (0.37), followed by TM$<$0.4--IDR on PPIS (0.24); IDR--NewEC is near zero on every task (max 0.03). The $J=0.3$ reference line (dotted grey) is shown for context.}
    \label{fig:ood_orthogonality}
\end{figure}

\paragraph{OOD orthogonality.} A prerequisite for multi-axis OOD evaluation is that individual axes capture complementary rather than redundant distributional shifts. We quantified pairwise overlap between OOD scenarios by computing Jaccard similarity $J(A,B) = |A \cap B| / |A \cup B|$ over the test set of each task. Figure~\ref{fig:ood_orthogonality} summarizes the results.

Across 301 OOD-axis pairs computed over all tasks, the mean Jaccard is 0.071. A total of 121 pairs are perfectly orthogonal ($J=0$), including logically exclusive scenarios such as ExtremeShort versus ExtremeLong. Only thirteen pairs exceed $J>0.5$: eleven are Orphan versus the lowest sequence-identity rung (Seq$<$30\%), which is expected because Orphan proteins are a limiting subset of the low-identity set, and two occur in LBA, where sequence and structural novelty are coupled under the complex-level symmetric TM criterion (Seq$<$30\% vs.\ TM$<$0.5, $J=0.524$; Orphan vs.\ TM$<$0.5, $J=0.522$). The remaining 288 pairs all have $J \le 0.448$, with 75\% of pairs below 0.055. This confirms that POOR's OOD axes capture largely independent distributional shifts and are suitable for multi-axis evaluation.

\section{Experiments and Analysis}
\label{sec:experiments}

We benchmark five representative models spanning two architectural families: four protein language models---ESM-2 at three scales (35M, 150M, 650M)~\citep{lin2023evolutionary} and the structure-aware SaProt-650M~\citep{su2024saprot}---and the purely structure-based GVP-GNN~\citep{jing2021learning}. The four PLMs are evaluated with frozen backbone weights: residue representations are extracted once and cached, projected to 480 dimensions, and fed into a randomly initialized six-layer Transformer adapter with a task-specific output head, which is the only component trained on each task's training split (Appendix~\ref{app:training-configuration}), whereas GVP-GNN is trained end-to-end on each task. Unless stated otherwise, every model is scored with each task's designated metric (Table~\ref{tab:task_overview}) on the Default test subset and on each OOD stratum, and robustness is summarized by ProDPR together with the worst-stratum retention (Section~\ref{ssec:metric}); ProDPR uses the InD reference pool throughout unless explicitly noted (Appendix~\ref{app:prodpr}).
We first define the metric (Section~\ref{ssec:metric}), then profile a single representative model across all tasks and scenarios (Section~\ref{ssec:esm2-landscape}), compare single-axis against fused multi-axis shifts (Section~\ref{ssec:single-vs-multi}), and finally isolate the effects of model scale and fine-tuning regime within a single model family (Section~\ref{ssec:scaling-finetuning}).

\subsection{A Unified OOD Evaluation Metric}
\label{ssec:metric}

Comparing OOD robustness across POOR's tasks is nontrivial for two reasons. First, the tasks rely on heterogeneous metrics---Fmax for multi-label function annotation, macro-F1 for classification, Spearman correlation for regression---whose raw values live on different scales and are differentially sensitive to label priors, so a fixed performance drop does not carry the same meaning across tasks. Second, the OOD scenarios defined in Section~\ref{sec:benchmark} are not mutually exclusive: a test protein may be simultaneously remote in sequence, novel in fold, and extreme in length, and robustness under such fused high-dimensional shifts is precisely what a multi-axis benchmark must quantify. A single raw metric on a single OOD subset cannot serve either purpose, because it conflates the effect of the shift itself with differences in subset composition and label distribution.

We therefore introduce \textbf{ProDPR} (Protein Distributional Performance Retention), a unified robustness measure built on three principles. 
\emph{Null-adjusted utility}: every task metric is centered by the performance of a task-specific non-informative predictor, such as a label-prior baseline, so that scores from heterogeneous metrics become commensurable. 
\emph{Shift isolation by matching}: rather than reporting raw performance on an OOD subset, ProDPR compares each OOD stratum against a counterfactual reference subset of test proteins that are shift-free on the evaluated axes; when only a subset of descriptor axes is evaluated, the reference is additionally matched on the remaining OOD axes, so that the comparison isolates the target shift rather than composition differences. The resulting per-stratum \emph{retention} quantifies the fraction of effective predictive utility a model preserves when the shift is applied in isolation. 
\emph{Explicit aggregation over strata}: test proteins are partitioned into biologically interpretable strata covering both single-axis scenarios and their combinations; strata without sufficient support are discarded, and per-stratum retentions are combined with macro weights by default, so that rare but hard scenarios are not swamped by the in-distribution majority. The same construction applies unchanged whether a stratum is defined by one axis or by an intersection of several, which is what makes fused multi-axis evaluation a special case rather than an add-on.

ProDPR yields a single robustness score per task, which we macro-average across tasks for a benchmark-level summary. Because averages can hide catastrophic but localized failures, we additionally report the \emph{worst-stratum retention}, the minimum retention over all strata. Together these two quantities answer the two questions POOR is designed to ask: how much utility current models retain under realistic distribution shift, and where they break first. Formal definitions of the descriptor space, the matching procedure, and the estimators are deferred to Appendix~\ref{app:prodpr}.

\subsection{OOD Generalization Landscape}
\label{ssec:esm2-landscape}

We first profile a single representative model, ESM2-650M, across all ten tasks (twelve task configurations) and twelve OOD scenarios per task---the ten representative axes of Figure~\ref{fig:ood_orthogonality} plus the two extreme-length axes. Table~\ref{tab:esm2-650m-ood} reports the raw task metric on each stratum (mean $\pm$ std over five runs). Reading one row of Table~\ref{tab:esm2-650m-ood} ranks the scenarios by generalization difficulty for that task; comparing these rankings across tasks reveals which shift family dominates each task's failure modes.

Three patterns emerge. 
First, structural novelty is the dominant failure axis for sequence-based function annotation: at TM$<$0.7, F$_{\max}$ falls to 0.272, 0.168, and 0.213 on EC, GO-BP, and GO-MF---drops of 64\%, 73\%, and 67\% from Default (0.756/0.622/0.655), and far below the corresponding Seq$<$70 strata (0.724/0.544/0.606). Only a few strata are comparably catastrophic: extreme-short proteins (0.187) and long-tail labels (0.193) on EC, and Orphan proteins on GO-BP (0.153). GO-CC is the exception among the annotation tasks, degrading mildly under structural novelty (0.454 at TM$<$0.7) and instead bottoming out on long-tail labels (0.361); for fold classification, the discrete superfamily holdout (accuracy 0.297) is much harder than any similarity-graded stratum. 
Second, extreme lengths and holdout scenarios are the hardest conditions for the enzyme-property and site-prediction tasks: the fold holdout reduces kcat prediction to near-zero correlation (Spearman 0.017), unseen EC annotations drive LBA below chance ($-0.012$), and extreme-length proteins form the worst stratum for pH (ExtremeShort, 0.069), LBS (ExtremeShort, AUROC 0.644), and PPIS (ExtremeLong, AUROC 0.575). Length shifts are not uniformly harmful, however---extreme-long chains \emph{improve} optimal-pH prediction (0.565 vs.\ 0.438 at Default)---cautioning against treating every OOD stratum as monotonic degradation. 
Third, pair-level interaction prediction is comparatively robust on every axis: no stratum degrades PPI by more than $0.05$ AUROC relative to its Default ($0.749$; worst $0.701$ at TM$<$0.7), and several strata exceed Default---most notably under functional novelty ($0.868$ at NewEC, $0.846$ at LongTail)---suggesting that interaction cues degrade more gracefully under single-protein novelty than single-chain representations do.

\newcommand{\spm}{\mathbin{\scriptscriptstyle\pm}}

\begin{table}[t]
  \centering
  \caption{Default and out-of-distribution (OOD) performance of ESM2-650M across 12 protein prediction tasks. Results are reported as mean $\spm$ standard deviation over five runs. Arrows indicate the preferred metric direction. For each task, the hardest available OOD setting is shown in \textbf{bold}; Default is excluded from this selection. Unavailable task--scenario combinations are denoted by an em dash.}
  \label{tab:esm2-650m-ood}

  \setlength{\tabcolsep}{1.55pt}
  \renewcommand{\arraystretch}{1.18}

  \resizebox{\linewidth}{!}{%
  \begin{tabular}{ll*{12}{c}}
    \toprule
    Task & Metric
      & Default
      & \shortstack{Seq.\\0.7}
      & \shortstack{TM-score\\0.7}
      & IDR
      & Orphan
      & \shortstack{Extreme\\Short}
      & \shortstack{Extreme\\Long}
      & \shortstack{Fold\\Holdout}
      & \shortstack{Superfamily\\Holdout}
      & \shortstack{New\\EC}
      & \shortstack{Long\\Tail$^{\dagger}$}
      & \shortstack{Combinatorial\\Function} \\
    \midrule

EC
  & $\mathrm{F}_{\max}\uparrow$
  & $0.756\spm.014$
  & $0.724\spm.013$
  & $0.272\spm.016$
  & $0.389\spm.048$
  & $0.349\spm.018$
  & $\mathbf{0.187\spm.026}$
  & $0.643\spm.130$
  & $0.204\spm.048$
  & $0.467\spm.035$
  & $0.520\spm.010$
  & $0.193\spm.028$
  & $0.406\spm.024$ \\

Fold
  & Accuracy$\uparrow$
  & $0.842\spm.006$
  & $0.818\spm.007$
  & $0.428\spm.019$
  & $0.613\spm.034$
  & $0.587\spm.012$
  & $0.587\spm.022$
  & \textemdash
  & \textemdash
  & $\mathbf{0.297\spm.017}$
  & $0.702\spm.036$
  & $0.337\spm.019$
  & \textemdash \\

GO-BP
  & $\mathrm{F}_{\max}\uparrow$
  & $0.622\spm.003$
  & $0.544\spm.004$
  & $0.168\spm.006$
  & $0.643\spm.010$
  & $\mathbf{0.153\spm.008}$
  & $0.480\spm.007$
  & $0.335\spm.026$
  & $0.165\spm.015$
  & $0.223\spm.006$
  & $0.386\spm.019$
  & $0.325\spm.003$
  & $0.314\spm.004$ \\

GO-CC
  & $\mathrm{F}_{\max}\uparrow$
  & $0.589\spm.010$
  & $0.566\spm.012$
  & $0.454\spm.016$
  & $0.568\spm.031$
  & $0.459\spm.015$
  & $0.547\spm.014$
  & $0.507\spm.026$
  & $0.460\spm.020$
  & $0.449\spm.025$
  & $0.556\spm.014$
  & $\mathbf{0.361\spm.010}$
  & $0.405\spm.007$ \\

GO-MF
  & $\mathrm{F}_{\max}\uparrow$
  & $0.655\spm.008$
  & $0.606\spm.007$
  & $\mathbf{0.213\spm.017}$
  & $0.638\spm.023$
  & $0.251\spm.017$
  & $0.344\spm.007$
  & $0.468\spm.028$
  & $0.347\spm.047$
  & $0.324\spm.022$
  & $0.618\spm.014$
  & $0.362\spm.024$
  & $0.436\spm.013$ \\

Kcat
  & Spearman $\rho\uparrow$
  & $0.356\spm.043$
  & $0.369\spm.022$
  & $0.099\spm.140$
  & $0.430\spm.092$
  & $0.197\spm.052$
  & $0.134\spm.079$
  & $0.250\spm.081$
  & $\mathbf{0.017\spm.060}$
  & $0.175\spm.082$
  & $0.339\spm.095$
  & $0.319\spm.052$
  & \textemdash \\

LBA
  & Spearman $\rho\uparrow$
  & $0.613\spm.009$
  & $0.222\spm.025$
  & $0.310\spm.031$
  & $0.591\spm.024$
  & $0.117\spm.058$
  & $0.326\spm.300$
  & $0.536\spm.024$
  & $0.221\spm.055$
  & $0.173\spm.078$
  & $\mathbf{-0.012\spm.074}$
  & $0.509\spm.036$
  & \textemdash \\

LBS
  & AUROC$\uparrow$
  & $0.936\spm.001$
  & $0.927\spm.001$
  & $0.826\spm.004$
  & $0.820\spm.006$
  & $0.844\spm.005$
  & $\mathbf{0.644\spm.010}$
  & $0.900\spm.004$
  & $0.885\spm.012$
  & $0.923\spm.006$
  & $0.942\spm.001$
  & $0.810\spm.009$
  & \textemdash \\

pH
  & Spearman $\rho\uparrow$
  & $0.438\spm.016$
  & $0.391\spm.015$
  & $0.251\spm.038$
  & $0.422\spm.073$
  & $0.183\spm.033$
  & $\mathbf{0.069\spm.094}$
  & $0.565\spm.027$
  & $0.311\spm.044$
  & $0.280\spm.022$
  & $0.272\spm.028$
  & $0.249\spm.049$
  & \textemdash \\

PPI
  & AUROC$\uparrow$
  & $0.749\spm.005$
  & $0.771\spm.006$
  & $\mathbf{0.701\spm.013}$
  & $0.705\spm.006$
  & $0.716\spm.013$
  & $0.742\spm.013$
  & $0.714\spm.018$
  & $0.852\spm.049$
  & $0.762\spm.024$
  & $0.868\spm.022$
  & $0.846\spm.015$
  & \textemdash \\

PPIS
  & AUROC$\uparrow$
  & $0.772\spm.002$
  & $0.769\spm.003$
  & $0.684\spm.007$
  & $0.737\spm.004$
  & $0.700\spm.006$
  & $0.631\spm.010$
  & $\mathbf{0.575\spm.018}$
  & $0.721\spm.009$
  & $0.710\spm.003$
  & $0.780\spm.003$
  & $0.751\spm.005$
  & \textemdash \\

SSP
  & Residue acc.$\uparrow$
  & $0.791\spm.001$
  & $0.770\spm.001$
  & $\mathbf{0.680\spm.002}$
  & $0.840\spm.002$
  & $0.715\spm.002$
  & \textemdash
  & $0.683\spm.001$
  & $0.765\spm.006$
  & $0.736\spm.002$
  & $0.777\spm.001$
  & $0.717\spm.002$
  & \textemdash \\

    \bottomrule
  \end{tabular}%
  }

  \vspace{3pt}
  \parbox{\linewidth}{\scriptsize
  EC: enzyme commission; GO-BP/CC/MF: Gene Ontology biological process/cellular component/molecular function; LBA: ligand-binding affinity; LBS: ligand-binding site; PPI: protein--protein interaction; PPIS: protein--protein interaction site; SSP: secondary-structure prediction; IDR: intrinsically disordered region. $^{\dagger}$For each task, Long Tail is selected from all available Long-Tail thresholds with more than 100 samples by the lowest ProDPR (performance retention relative to the InD reference).}
\end{table}

\subsection{Single-Axis versus Fused Multi-Axis OOD Shifts}
\label{ssec:single-vs-multi}

The strata examined above isolate one shift at a time, but proteins in the wild routinely depart from the training distribution along several axes at once. To quantify this compounding effect, we evaluate each model on three complementary single-axis strata---low sequence identity (SeqID$<0.7$), low structural similarity (TM-score$<0.7$), and unseen level-4 EC annotations (New EC-L4)---one axis per biological dimension of the POOR taxonomy, together with their intersection, i.e., the fused stratum of test proteins flagged on all three axes simultaneously. Every stratum is scored against a matched shift-free reference, and Figure~\ref{fig:overview}c reports the resulting worst-stratum retention (Section~\ref{ssec:metric}), task-averaged over the twelve task configurations, so that the comparison reflects where each model breaks first rather than its average case. If a fused shift were no harder than its hardest component, fused retention would track the minimum of the three single-axis retentions; a systematic drop below that minimum indicates super-additive difficulty, meaning that the axes compound rather than merely co-occur.

\paragraph{Fused shifts are consistently the hardest.} For every model, the fused condition yields the lowest worst-stratum retention of the four (Figure~\ref{fig:overview}c): $0.103$ (ESM-2 35M), $0.307$ (ESM-2 150M), $0.227$ (ESM-2 650M), $0.423$ (GVP-GNN), and $0.334$ (SaProt-650M). More importantly, fused retention falls \emph{below} each model's hardest single axis by $0.09$--$0.38$ (on average $0.20$). In the worst case, ESM-2 35M retains only about one-tenth of its shift-free utility on the hardest task under the joint shift. Multi-axis shifts therefore compound super-additively: evaluating one axis at a time systematically overestimates robustness under realistic, jointly shifted proteins.

\paragraph{Single-axis difficulty is axis- and model-dependent.} Among the individual axes, structural novelty (TM-score$<0.7$) is the hardest single shift for all five models (worst-stratum retention $0.423$--$0.515$), whereas low sequence identity is the mildest for the four PLMs ($0.704$--$0.787$) and New EC-L4 the mildest for GVP-GNN ($0.748$). The compounding gap is smallest for GVP-GNN ($0.423$ fused vs.\ $0.515$ structural), indicating that for a purely structure-based model the fused worst case is dominated by the structural axis alone, whereas protein language models degrade far more sharply under the joint shift---and non-monotonically with scale (ESM-2: $0.103 \to 0.307 \to 0.227$). These patterns confirm that OOD factors interact rather than act independently, and motivate POOR's joint multi-axis stratification as the default evaluation mode.

\subsection{Model Scale and Fine-Tuning Regime Shape OOD Overfitting}
\label{ssec:scaling-finetuning}

The cross-model comparison above changes model architecture and input modality simultaneously. We next isolate two factors that can be controlled within one pretrained model family: parameter count and downstream training regime. On the POOR-EC task, we evaluate ESM-2 at five scales (8M, 35M, 150M, 650M, and 3B parameters) using either full fine-tuning or a linear probe. Both regimes use a batch size of 32; full fine-tuning updates the entire network with a learning rate of $10^{-5}$, whereas the linear probe freezes the pretrained backbone and trains only the prediction head with a learning rate of $10^{-3}$. We report F-max on the training split and the Default test subset ($n=4{,}243$), together with ProDPR over the POOR-EC OOD strata. This controlled comparison tests whether increased capacity translates into transferable task knowledge or instead amplifies adaptation to the training distribution.

\begin{figure}[t]
    \centering
    \includegraphics[width=\linewidth]{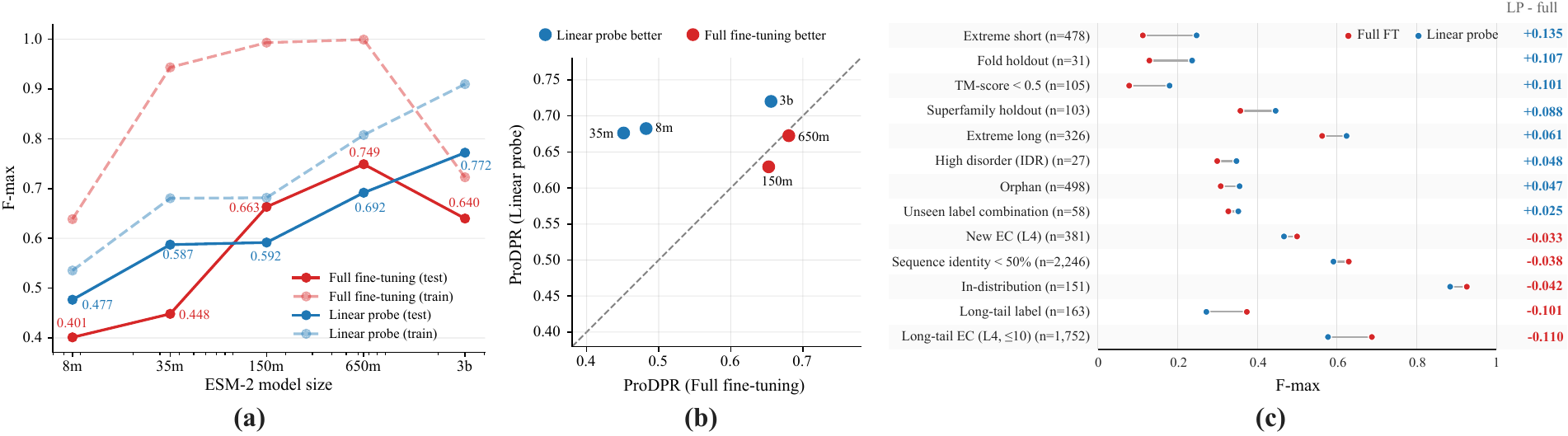}
    \caption{\textbf{Effects of model scale and training regime on POOR-EC generalization.}
    (a) Train and Default-test F-max for full fine-tuning (Full FT) and linear probing across five ESM-2 scales. Solid lines denote test performance and translucent dashed lines denote training performance; test values are annotated.
    (b) ProDPR for the same model--training combinations. Higher values indicate that more effective predictive utility is retained across OOD strata.
    (c) F-max on representative subsets for ESM-2-650M. Rows are ordered by the difference between linear probing and full fine-tuning (LP $-$ full); sample counts are shown in parentheses. Blue differences favor the linear probe and red differences favor full fine-tuning.}
    \label{fig:scaling-finetuning}
\end{figure}

Figure~\ref{fig:scaling-finetuning} summarizes the results, which decompose into four observations. 
First, stronger fitting capacity does not imply stronger test performance: full fine-tuning nearly memorizes the training set at 35M, 150M, and 650M (train F-max $0.944$, $0.993$, $0.999$) yet tests far lower ($0.448$, $0.663$, $0.749$), and at the two smallest scales it is even outperformed on the test set by the linear probe (8M: $0.401$ vs.\ $0.477$; 35M: $0.448$ vs.\ $0.587$); the ProDPR gap in Figure~\ref{fig:scaling-finetuning}b mirrors this, with the linear probe retaining substantially more utility at 8M and 35M ($0.68$ vs.\ $0.48$ and $0.68$ vs.\ $0.45$). 
Second, the overfitting of full fine-tuning is itself scale-dependent: the train--test gap shrinks from $0.495$ at 35M to $0.330$ at 150M and $0.250$ at 650M, suggesting that intermediate-scale models preserve more pretrained knowledge under full adaptation---plausibly because the smallest models are more prone to catastrophic forgetting---yet they still trail the linear probe on a majority of OOD subsets (eight of thirteen in Figure~\ref{fig:scaling-finetuning}c, with the linear probe's largest gains on extreme-short proteins, $+0.135$ F-max, topology holdouts, $+0.107$, and TM-score$<0.5$, $+0.101$), so that aggregate ProDPR is nearly tied at these scales ($0.65$ vs.\ $0.63$ at 150M; $0.68$ vs.\ $0.67$ at 650M). 
Third, the performance drop of full fine-tuning at 3B (test F-max $0.640$) is better explained by \emph{underfitting} than by overfitting: under the same fixed training recipe its training F-max reaches only $0.723$, indicating that the shared optimization configuration, rather than excess capacity, is the bottleneck at this scale. 
Finally, the linear probe improves monotonically with model scale on the test set ($0.477 \to 0.587 \to 0.592 \to 0.692 \to 0.772$) while its ProDPR remains comparatively stable ($0.63$--$0.72$, peaking at 3B), indicating that probing a frozen backbone rarely overfits and more faithfully reflects the pretrained model's inherent capability. Where the two regimes differ, their failure modes differ as well: the linear probe is stronger under structural novelty and extreme inputs, whereas full fine-tuning better exploits task-specific supervision for rare or familiar functional labels (long-tail EC $+0.110$, long-tail task labels $+0.101$); model scale and training regime should therefore be reported together in OOD evaluation.

\section{Conclusion}
\label{sec:conclusion}

We presented \textbf{POOR}, a multi-axis OOD benchmark that re-organizes ten established protein understanding tasks (twelve task configurations) under 24--28 graded, composable OOD scenario flags per task, spanning sequence/evolutionary, structural, and functional novelty, together with \textbf{ProDPR}, a null-adjusted retention metric referenced to shift-free controls, which applies unchanged to single-axis strata and their high-dimensional combinations. Systematic evaluation of protein language models, a structure-aware PLM, and a structure-based graph network yields three main conclusions: in-distribution performance is a poor proxy for OOD robustness, with model rankings reordering once utility is measured against shift-free (in-distribution) references; robustness is axis- and modality-dependent, with structural novelty dominating sequence-based failures, structural inductive biases prevailing on structure- and interaction-centric tasks, and increased capacity helping mainly when the pretrained representation is preserved; and, most importantly, OOD factors interact rather than act independently---fused multi-axis strata are consistently the hardest condition for every model, falling below even the hardest single-axis stratum, so single-axis protocols systematically underestimate realistic deployment difficulty. Our study is bounded by its reliance on structure-resolved resources, a five-model suite with a single-task scaling analysis, and ProDPR's design choices in matching and aggregation; we nonetheless expect POOR's flag-annotation pipeline and composable strata to serve as an extensible testbed for shift-aware training methods, and hope that reference-based, multi-axis retention moves reported progress in protein modeling closer to open-world reliability.

\bibliography{iclr2027_conference}
\bibliographystyle{iclr2027_conference}

\appendix

\section{Protein OOD Evaluation with ProDPR}
\label{app:prodpr}

Protein out-of-distribution (OOD) generalization is inherently multi-factorial. A test protein may differ from the training distribution in sequence space, structure space, annotation space, or in a combination of these factors. We therefore do not model protein OOD as a one-dimensional similarity curve. Instead, we define protein OOD evaluation over a high-dimensional descriptor space and derive \emph{ProDPR}, short for Protein Distributional Performance Retention, as a finite-sample estimator of an OOD-space retention functional.

\subsection{Problem Setup and the ProDPR Estimator}
\label{app:prodpr-estimator}

Let \(P^{\mathrm{te}}_{t}\) denote the test distribution for task \(t\) over protein-label pairs \((X,Y)\). A model \(f\) is evaluated by a task-specific utility functional \(\mathcal{M}_{t}(f;P)\), where larger values indicate better performance. In practice, \(\mathcal{M}_{t}\) is instantiated by the corresponding empirical metric, such as Fmax for multi-label GO prediction, macro-F1 for classification, Spearman correlation for regression, or TM-score/LDDT for structure prediction. To place heterogeneous tasks and metrics on a common scale, we define the null-adjusted effective utility
\begin{equation}
\Delta_{t}(f;P)
=
\mathcal{M}_{t}(f;P)
-
\mathcal{M}_{t}(f_{\mathrm{null}};P),
\label{eq:effective-utility-population}
\end{equation}
where \(f_{\mathrm{null}}\) is a task-specific non-informative predictor, such as a label-prior baseline.

Each protein \(x\) is mapped to a task-specific OOD descriptor
\begin{equation}
\mathbf{z}_{t}(x)
=
\left[
\mathbf{c}_{t}(x),
\mathbf{a}_{t}(x)
\right]
\in
\mathcal{Z}_{t},
\label{eq:ood-descriptor-space}
\end{equation}
where \(\mathbf{c}_{t}(x)\) contains continuous or discretized novelty coordinates, and \(\mathbf{a}_{t}(x)\) contains binary biological scenario annotations. For example, \(\mathbf{c}_{t}(x)\) may include sequence novelty, structural novelty, length novelty, and label-cardinality novelty, whereas \(\mathbf{a}_{t}(x)\) may encode IDR, orphan, long-tail, new-function, or combinatorial-function annotations. Sequence and structural novelty are computed from maximum similarity to the training set:
\begin{equation}
\nu_{\mathrm{seq}}(x)
=
1-
\max_{z\in\mathcal{D}^{\mathrm{tr}}_{t}}
s_{\mathrm{seq}}(x,z),
\qquad
\nu_{\mathrm{str}}(x)
=
1-
\max_{z\in\mathcal{D}^{\mathrm{tr}}_{t}}
s_{\mathrm{str}}(x,z),
\label{eq:novelty-coordinates}
\end{equation}
where \(s_{\mathrm{seq}}\) can be computed from coverage-corrected sequence identity, and \(s_{\mathrm{str}}\) can be computed from a symmetric structural similarity score such as \(\min\{\mathrm{TM}(x,z),\mathrm{TM}(z,x)\}\).

At the population level, an ideal OOD evaluation functional would measure the expected retained utility over the descriptor space \(\mathcal{Z}_{t}\). Let \(P^{z}_{t}\) denote the conditional test distribution of \((X,Y)\) given \(\mathbf{z}_{t}(X)=z\), and let \(Q^{z}_{t}\) denote a counterfactual reference distribution that removes the OOD shift represented by \(z\) while preserving relevant nuisance factors. Given an evaluation measure \(\mu_{t}\) over \(\mathcal{Z}_{t}\), the population form of ProDPR is
\begin{equation}
\mathcal{R}_{t}(f;\mu_{t})
=
\int_{\mathcal{Z}_{t}}
\frac{
\Delta_{t}(f;P^{z}_{t})
}{
\Delta_{t}(f;Q^{z}_{t})+\epsilon
}
\,d\mu_{t}(z),
\label{eq:population-prodpr}
\end{equation}
where \(\epsilon>0\) is a small constant for numerical stability. This quantity measures the expected fraction of effective predictive utility retained across the protein OOD descriptor space.

\paragraph{Stratification.}
Since exact conditioning on a high-dimensional continuous--discrete descriptor is statistically infeasible, we estimate Eq.~\ref{eq:population-prodpr} by partitioning \(\mathcal{Z}_{t}\) into a finite collection of biologically interpretable OOD strata:
\begin{equation}
\mathcal{P}_{t}
=
\{A_{t,1},A_{t,2},\ldots,A_{t,L_{t}}\},
\qquad
A_{t,\ell}\subseteq\mathcal{Z}_{t}.
\label{eq:ood-partition}
\end{equation}
Concretely, given a selected set of descriptor axes, every test protein is assigned to exactly one cell of the joint cross of those axes---its sequence-novelty bin, its structure-novelty bin, and its joint binary pattern over the selected scenario axes---so each stratum may correspond to a joint sequence--structure novelty region, a biological scenario pattern, or an interaction between novelty and scenario annotations. The cell in which every selected axis sits at its shift-free state (the highest-similarity bins and no active scenario flag) defines the reference population rather than an OOD region and is excluded from the strata. The induced test subset of a stratum is
\begin{equation}
\mathcal{E}_{t,\ell}
=
\left\{
x\in\mathcal{D}^{\mathrm{te}}_{t}
:
\mathbf{z}_{t}(x)\in A_{t,\ell}
\right\}.
\label{eq:evaluated-stratum}
\end{equation}
Only strata with sufficient support are retained:
\begin{equation}
\Omega_{t}
=
\left\{
\ell
:
|\mathcal{E}_{t,\ell}|\geq n_{\min}
\right\}.
\label{eq:valid-strata}
\end{equation}
Cells with fewer than \(n_{\min}\) proteins are discarded; an axis whose proteins all fall into discarded cells may be reintroduced as a single-axis stratum when it retains at least \(n_{\min}\) otherwise-uncovered proteins. Each protein contributes to at most one stratum, so the retained strata are mutually disjoint, although they need not cover the whole test set.

\paragraph{Reference pools.}
For each valid stratum \(\ell\in\Omega_{t}\), we construct a counterfactual reference subset \(\mathcal{B}_{t,\ell}\) whose role is to provide the performance level expected after removing the evaluated OOD shift. All pools are built from test proteins with completely computed OOD annotations. We define three reference pools:
\begin{itemize}
\item the \emph{InD pool}: test proteins at the shift-free state of \emph{every} descriptor axis (all novelty axes in their highest-similarity bins and all scenario flags inactive);
\item the \emph{Default pool}: all test proteins with fully computed OOD annotations, used without further filtering;
\item the \emph{Auto pool}: proteins that are shift-free on the \emph{selected} axes, preferring the highest-similarity bins, constructed by a tiered relaxation within the Default pool (Section~\ref{app:prodpr-sampling}).
\end{itemize}
Under the InD and Default pools the reference subset is the whole pool, \(\mathcal{B}_{t,\ell}=\mathcal{R}_{t}\), identical and deterministic across strata. Under the Auto pool, \(\mathcal{B}_{t,\ell}\) is a background-matched control sample drawn per stratum (Section~\ref{app:prodpr-sampling}). Unless stated otherwise, \textbf{all experimental results in this paper use the InD pool in full}.

The retained utility of model \(f\) on OOD stratum \(\ell\) is then
\begin{equation}
r_{t}(f,\ell)
=
\frac{
M_{t}(f,\mathcal{E}_{t,\ell})
-
M_{t}(f_{\mathrm{null}},\mathcal{E}_{t,\ell})
}{
M_{t}(f,\mathcal{B}_{t,\ell})
-
M_{t}(f_{\mathrm{null}},\mathcal{B}_{t,\ell})
+
\epsilon
}.
\label{eq:stratum-retention}
\end{equation}
Finally, the empirical ProDPR score is the finite-stratum approximation of Eq.~\ref{eq:population-prodpr}:
\begin{equation}
\mathrm{ProDPR}_{t}(f)
=
\sum_{\ell\in\Omega_{t}}
\mu_{t}(\ell)
r_{t}(f,\ell),
\qquad
\sum_{\ell\in\Omega_{t}}\mu_{t}(\ell)=1,
\qquad
\mu_{t}(\ell)\geq 0.
\label{eq:empirical-prodpr}
\end{equation}
By default, we use macro weights \(\mu_{t}(\ell)=1/|\Omega_{t}|\), assigning equal importance to all valid OOD strata. Alternatively, \(\mu_{t}\) can be specified according to the intended biological use case or the desired OOD composition of the target protein dataset. Thus, ProDPR is not a post-hoc aggregation of separate OOD scores; it is a finite-sample estimator of a single high-dimensional OOD retention functional.

We also report the worst-stratum retention within each task:
\begin{equation}
\mathrm{WorstStratum}_{t}(f)
=
\min_{\ell\in\Omega_{t}}
r_{t}(f,\ell),
\label{eq:worst-stratum}
\end{equation}
which captures failure modes that may be hidden by average performance.

\subsection{Background-Matched Control Sampling}
\label{app:prodpr-sampling}

This section describes the reference construction used under the Auto pool, the only pool mode that involves sampling. Its purpose is to isolate the evaluated axes: the reference should sit at the shift-free state of the \emph{selected} axes while reproducing the stratum's composition on all \emph{remaining} descriptor dimensions, so that the retention ratio in Eq.~\ref{eq:stratum-retention} attributes utility differences to the evaluated shift alone.

\paragraph{Auto pool construction.}
Candidates are Default-annotated test proteins with no active flag on any selected scenario axis, preferring proteins in the highest-similarity novelty bins; when this strictest definition leaves too few proteins for a stable denominator, the similarity requirements are progressively relaxed until at least \(n_{\min}\) proteins are available. The Auto pool therefore contains only proteins at the shift-free state of the selected axes, while their values on unselected axes are left unrestricted---those dimensions are balanced by the matching step below.

\paragraph{Background profile.}
When evaluation uses only a subset of the available descriptor axes, we summarize the remaining dimensions by the background profile
\begin{equation}
H_{t}(x)
=
\left(
\mathbf{a}^{\mathrm{bg}}_{t}(x),
b^{\mathrm{bg}}_{\mathrm{seq}}(x),
b^{\mathrm{bg}}_{\mathrm{str}}(x)
\right),
\label{eq:matching-profile}
\end{equation}
where \(\mathbf{a}^{\mathrm{bg}}_{t}(x)\) is the joint binary pattern over the scenario axes \emph{not} selected for evaluation, and \(b^{\mathrm{bg}}_{\mathrm{seq}}(x)\), \(b^{\mathrm{bg}}_{\mathrm{str}}(x)\) are the novelty bins of the sequence/structure axes when these are disabled as evaluation axes. When every available axis is selected, no background dimensions remain and the reference is the whole pool.

The reference distribution is obtained by balancing the background-profile distribution of the evaluated stratum. In population form, this corresponds to
\begin{equation}
Q_{t,\ell}
=
\sum_{h}
P_{t,\ell}(H_{t}=h)
\,
P_{\mathcal{R}_{t}}
\left(
\cdot
\mid
H_{t}=h
\right),
\label{eq:balanced-reference-population}
\end{equation}
where \(P_{t,\ell}\) is the conditional distribution induced by \(\mathcal{E}_{t,\ell}\), and \(P_{\mathcal{R}_{t}}\) is the distribution induced by the Auto pool. Empirically, this balanced reference is implemented by stratified sampling:
\begin{equation}
\mathcal{B}_{t,\ell}
=
\bigcup_{h}
\operatorname{Sample}
\left(
\mathcal{R}_{t,h},
|\mathcal{E}_{t,\ell,h}|
\right),
\label{eq:balanced-reference-empirical}
\end{equation}
where
\begin{equation}
\mathcal{E}_{t,\ell,h}
=
\{x\in\mathcal{E}_{t,\ell}:H_{t}(x)=h\},
\qquad
\mathcal{R}_{t,h}
=
\{x\in\mathcal{R}_{t}:H_{t}(x)=h\}.
\label{eq:matched-subsets}
\end{equation}
For each background profile \(h\) present in the stratum, an equal number of controls is drawn from pool proteins sharing that exact profile, so the only systematic difference between a stratum and its reference lies on the evaluated axes. Sampling is without replacement; profile groups whose candidate set is no larger than the request are taken in full, and groups with no matching candidates in the pool fall back to sampling from the whole pool.

\paragraph{Monte Carlo averaging.}
A single matched draw is noisy when profile cells are small. We therefore draw \(K=50\) independent matched references per stratum, average the reference metrics of both the model and the null predictor over the \(K\) draws, and compute the retention in Eq.~\ref{eq:stratum-retention} once from the averaged metrics. This approximates the expectation under the balanced reference distribution in Eq.~\ref{eq:balanced-reference-population} and removes single-draw Monte Carlo noise.

\section{Split Construction Protocol}
\label{app:split_protocol}

All tasks follow a three-stage protocol: (i) curation and quality control, (ii) redundancy reduction, and (iii) task-specific splitting with explicit leakage guards. Table~\ref{tab:split_protocol} summarizes the resulting protocols; final split sizes are reported in Table~\ref{tab:dataset_scale}.

\begin{table}[ht]
\centering
\small
\setlength{\tabcolsep}{4pt}
\caption{\textbf{Split construction protocols.} ``Temporal'' splits order samples by PDB deposition/release date so that the test set strictly postdates training. Guards are anti-leakage rules applied on top of the base split.}
\label{tab:split_protocol}
\begin{tabular}{@{}lp{3.2cm}p{3.9cm}p{4.6cm}@{}}
\hline
Task & Redundancy control & Base split (ratio) & Additional guards \\
\hline
Fold & CATH S95 (pre-filtered) & topology-stratified random (70:10:20) & EC7 (L1) domains reserved to test pre-split\\
EC, GO & 95\% seq-id clustering & temporal (72:8:20 / 63:7:30) & GO test-label evidence filter; label-frequency filter\\
kcat & UniProt-disjoint & random (70:10:20) & reactant Tanimoto guard ($\ge 0.6$) \\
pH & 95\% seq-id analysis & provenance-based (PDB $\to$ test; AF $\to$ train/val, 9:1) & --- \\
LBA & ligand Tanimoto clustering ($\ge 0.6$) & within-cluster temporal (70:10:20) & dissimilar-ligand fallback to train \\
LBS & ligand-wise 95\% seq-id & temporal (70:10:20) & val/test ligand Tanimoto filter ($>0.6$) \\
PPI & pair-level 95\% seq-id & temporal, PDB-disjoint (70:10:20) & per-split 1:1 negative resampling \\
PPIS & 95\% seq-id, 80\% coverage & random (72:8:20) & --- \\
SSP & 95\% seq-id clustering & temporal (72:8:20) & --- \\
\hline
\end{tabular}
\end{table}

\paragraph{Quality control.} Three checks are applied benchmark-wide. \emph{Structure--sequence consistency:} the sequence extracted from each structure file is aligned to the annotated sequence by global alignment with edlib~\citep{sosic2017edlib}; mismatched entries are corrected by re-extraction (LBA and LBS reach 100\% agreement), filtered at an identity threshold (0.90 for EC/GO; 0.95 for SSP), or, for pH, retained with quantified agreement (median identity 0.96) as a documented limitation. \emph{Residue-level label alignment:} for the per-residue tasks (LBS, PPIS, SSP), labels are re-mapped onto the structure-derived sequence by global alignment, unresolved or unannotated residues are masked with $-1$, and $\mathrm{len}(\text{labels})=\mathrm{len}(\text{sequence})$ is enforced for every sample. \emph{Sequence-legality screening:} modified residues are mapped to their standard parents (e.g., MSE $\to$ M, SEC $\to$ C), and non-standard symbols (X/B/Z/J/U) are removed before disorder prediction and similarity search.

\paragraph{Redundancy reduction.} Training-pool redundancy is reduced with MMseqs2 clustering at 95\% sequence identity (80\% coverage) for the chain-level tasks (EC/GO, PPIS, PPI, SSP), and in a ligand-wise manner for LBS so that the same chain bound to different ligands is preserved. Fold relies on the CATH S95 list, which is already non-redundant at 95\% identity, while kcat and LBA instead enforce protein-level disjointness and ligand-similarity guards, respectively. Representative selection prioritizes boundary-precise structure extraction, reviewed UniProt status, resolution, and annotation richness.

\paragraph{Splitting with leakage guards.} Split rules are task-specific and chosen to reflect realistic deployment. EC/GO, LBS, PPI, and SSP use temporal splits by PDB deposition or release date. Fold uses stratified random splitting at the topology level, with all EC7-carrying domains reserved exclusively for testing before the split and superfamily holdouts annotated post-split. PPIS uses random splitting after 95\%-identity deduplication, and kcat splits at the UniProt level so that no protein crosses splits. LBA clusters complexes by complete-linkage ligand Tanimoto similarity ($\ge 0.6$) and splits temporally within clusters. pH splits by structure provenance, assigning all experimental structures to test and AlphaFold models to train/validation, which makes the pH test set simultaneously a provenance-shift evaluation. Two further chemical-similarity guards apply to ligand-aware tasks: for kcat and LBA, validation/test samples whose reactants or ligands are too dissimilar from training (maximum Tanimoto $<0.6$) are moved back into training rather than left unevaluable, whereas LBS filters such validation/test ligands out. For PPI, negative pairs are resampled separately within each split from that split's own protein pool at a 1:1 ratio, excluding all known BIO/XTAL pairs, which prevents cross-split leakage through negative examples.

\paragraph{Extreme-length handling and sanity checks.} Chains longer than 2,000 residues are removed outright. Proteins of 60--1,000 residues form the normal pool; shorter or longer proteins are relocated to the test set as the ExtremeShort/ExtremeLong scenarios, except in Fold and LBA, where they remain in place and are flagged, and in SSP and PPI, where only extreme-long chains/pairs are relocated while extreme-short ones are split normally and flagged in place.
All splits are verified to be pairwise disjoint at the sample-identifier level (and at the PDB level for structure-derived tasks), and train/validation/test are compared on length, resolution, and label distributions to confirm the absence of artifacts.

\section{Dataset Statistics and Quality Details}
\label{app:dataset_statistics}

\subsection{Dataset Scale Overview}

Table~\ref{tab:dataset_scale} summarizes the scale and basic properties of each task in POOR. The benchmark contains 429,645 protein samples in total, split into 303,516 training, 37,642 validation, and 88,487 test instances. Tasks span three prediction paradigms: classification (fold, EC, GO, PPI), regression (enzyme kinetics, optimal pH, binding affinity), and per-residue prediction (binding site, protein-protein interface, secondary structure). Sequence lengths vary substantially across tasks, from median 133 aa in fold classification to 379 aa in enzyme kinetics. 
Four tasks (Fold, PPI, LBA, SSP) retain extreme-length proteins ($<60$ or $>$1000 aa) in their training/validation splits---for Fold and SSP these are exclusively short ($<$60 aa) chains---which ensures that models encounter length distributional shifts at test time rather than extrapolating from uniformly short training data; for the remaining tasks, extreme-length proteins appear only in the test set, while train/validation stay within the normal 60--1,000 aa range.

\begin{table}[ht]
\centering
\small
\setlength{\tabcolsep}{4pt}
\caption{\textbf{Dataset scale overview.} POOR comprises 429,645 samples across 10 tasks. CLS=classification, REG=regression, PER=per-residue. Median sequence lengths (min--max in aa) are shown. ``Extreme'' indicates whether train/val contain proteins $<$60 or $>$1000 aa.}
\label{tab:dataset_scale}
\begin{tabular}{llccccccl}
\hline
Task & Type & Train & Val & Test & Total & Labels/Range & Median Len. \\
\hline
Fold (CATH) & CLS & 43,473 & 6,132 & 12,911 & 62,516 & 1,163 classes & 133 (9--960) \\
EC & CLS & 15,389 & 1,687 & 5,047 & 22,123 & 260 classes & 298 (3--1,997) \\
GO-MF & CLS & 18,179 & 2,084 & 5,609 & 25,872 & 447 classes & 236 (3--1,997) \\
GO-CC & CLS & 13,878 & 1,730 & 5,613 & 21,221 & 264 classes & 222 (3--1,997) \\
GO-BP & CLS & 15,232 & 1,742 & 5,142 & 22,116 & 884 classes & 228 (3--1,997) \\
PPI & CLS & 58,968 & 8,394 & 16,264 & 83,626 & pos/neg & 280 (3--1,997) \\
\hline
Kcat & REG & 15,479 & 2,150 & 5,002 & 22,631 & $[-6.00, 6.00]$ & 379 (16--1,928) \\
pH & REG & 7,794 & 866 & 2,955 & 11,615 & $[1.50, 12.50]$ & 361 (23--1,476) \\
LBA & REG & 8,366 & 930 & 2,367 & 11,663 & $[0.40, 15.22]$ & 231 (1--1,504) \\
\hline
LBS & PER & 71,093 & 7,938 & 17,225 & 96,256 & binary & 291 (4--1,991) \\
PPIS & PER & 6,043 & 672 & 1,980 & 8,695 & binary & 220 (7--1,484) \\
SSP & PER & 29,622 & 3,317 & 8,372 & 41,311 & 8-state + DSSP & 222 (31--1,836) \\
\hline
\multicolumn{2}{l}{\textbf{Total}} & \textbf{303,516} & \textbf{37,642} & \textbf{88,487} & \textbf{429,645} & & & \\
\hline
\end{tabular}
\end{table}

\subsection{OOD Scenario Coverage Matrix}

Table~\ref{tab:ood_coverage} reports the proportion of test-set samples falling into each OOD scenario, per task. Coverage is defined as the fraction of the full test set (including the Default/ID subset) that satisfies the OOD criterion. A dash ($-$) indicates that the scenario is not applicable to the task. The matrix reveals a highly heterogeneous coverage landscape. LBA is the least sequence-diverged task (24.3\% of its test set below 90\% identity, 10.2\% below 30\%), whereas PPIS, SSP, and PPI are the most remote at the strict rungs (30.4\%, 24.1\%, and 22.5\% below 30\%); Orphan proteins are most frequent in PPIS (23.1\%). Structural novelty is densest in PPI (50.2\% below TM~0.9, 23.2\% below TM~0.7) and LBA (18.9\% below TM~0.7), and sparsest in kcat (2.1\% below TM~0.7). Functional novelty concentrates where enzyme annotations are central: New EC L4 affects 21.9\% of the pH and 17.1\% of the kcat test sets, long-tail EC L4 labels ($\le$10 training occurrences) cover 74.7\% of the pH test set, and unseen label combinations reach 15.7\% in GO-BP. CATH+TED-derived fold and superfamily holdouts are annotated on all tasks and are most populated in PPIS (3.3\%/11.9\%) and pH (3.1\%/10.5\%). The purely in-distribution residue varies widely: the InD subset (no flag on any axis) spans 1.7\% (pH) to 46.1\% (LBA) of the test set.

\begin{table}[ht]
\centering
\caption{\textbf{OOD scenario coverage matrix.} Each cell shows the percentage of the full test set belonging to the corresponding OOD scenario. A dash ($-$) means the scenario is not applicable to the task. Sequence-identity, TM-score, and Orphan flags are computed within the Default subset; samples set aside before splitting ($\mathrm{Default}=\mathrm{False}$, e.g., relocated extreme-length proteins) are uncomputed (NaN) on these axes and counted as not belonging. NewEC and LongTailEC follow all-not-in semantics against the training reference with frequency thresholds including 0. BP=GO-BP, CC=GO-CC, MF=GO-MF.}
\label{tab:ood_coverage}
\footnotesize
\setlength{\tabcolsep}{2pt}
\resizebox{\textwidth}{!}{%
\begin{tabular}{l|cccccccccccc}
\hline
OOD Scenario & kcat & pH & Fold & EC & BP & CC & MF & LBA & LBS & PPI & PPIS & SSP \\
\hline
Test set size & 5,002 & 2,955 & 12,911 & 5,047 & 5,142 & 5,613 & 5,609 & 2,367 & 17,225 & 16,264 & 1,980 & 8,372 \\
Default (ID) subset & 88.2\% & 91.9\% & 100.0\% & 84.1\% & 80.1\% & 75.8\% & 82.2\% & 100.0\% & 79.7\% & 91.9\% & 85.1\% & 99.0\% \\
InD subset (no OOD flag) & 7.3\% & 1.7\% & 14.0\% & 3.0\% & 3.3\% & 3.4\% & 3.5\% & 46.1\% & 30.2\% & 12.0\% & 6.8\% & 13.4\% \\
Extreme short ($<$60 aa) & 1.2\% & 0.9\% & 5.9\% & 9.5\% & 14.7\% & 19.4\% & 13.4\% & 0.6\% & 11.5\% & 4.4\% & 13.2\% & 3.5\% \\
Extreme long ($>$1000 aa) & 10.6\% & 7.1\% & $-$ & 6.5\% & 5.1\% & 4.8\% & 4.4\% & 12.8\% & 8.9\% & 8.1\% & 1.7\% & 1.0\% \\
SeqID $<$90\% & 78.7\% & 86.0\% & 79.4\% & 79.0\% & 74.6\% & 70.3\% & 76.7\% & 24.3\% & 45.9\% & 65.5\% & 73.6\% & 82.3\% \\
SeqID $<$80\% & 68.3\% & 81.1\% & 70.6\% & 71.9\% & 66.8\% & 62.6\% & 68.7\% & 21.0\% & 41.3\% & 60.6\% & 68.6\% & 73.3\% \\
SeqID $<$70\% & 61.2\% & 75.4\% & 62.8\% & 65.7\% & 59.2\% & 56.1\% & 61.2\% & 19.2\% & 37.3\% & 55.5\% & 65.6\% & 66.3\% \\
SeqID $<$60\% & 52.9\% & 68.5\% & 54.6\% & 57.1\% & 50.5\% & 49.3\% & 52.4\% & 17.3\% & 32.2\% & 49.8\% & 60.7\% & 60.1\% \\
SeqID $<$50\% & 42.9\% & 56.6\% & 43.3\% & 44.5\% & 41.1\% & 41.8\% & 42.3\% & 15.5\% & 26.5\% & 42.9\% & 53.8\% & 51.7\% \\
SeqID $<$40\% & 24.4\% & 40.5\% & 30.0\% & 28.7\% & 31.1\% & 33.3\% & 30.9\% & 12.4\% & 18.5\% & 33.8\% & 44.4\% & 39.2\% \\
SeqID $<$30\% & 7.7\% & 21.8\% & 18.2\% & 14.4\% & 20.6\% & 24.0\% & 20.0\% & 10.2\% & 10.8\% & 22.5\% & 30.4\% & 24.1\% \\
Orphan (no hit) & 3.5\% & 14.3\% & 15.3\% & 9.9\% & 16.2\% & 18.9\% & 16.1\% & 7.6\% & 7.6\% & 18.6\% & 23.1\% & 18.7\% \\
TM $<$0.9 & 19.1\% & 31.3\% & 31.2\% & 27.0\% & 33.3\% & 34.9\% & 32.8\% & 32.4\% & 17.5\% & 50.2\% & 38.9\% & 34.2\% \\
TM $<$0.8 & 6.8\% & 13.9\% & 13.6\% & 11.4\% & 17.5\% & 20.6\% & 16.2\% & 28.0\% & 7.6\% & 32.9\% & 21.5\% & 16.2\% \\
TM $<$0.7 & 2.1\% & 5.8\% & 6.5\% & 5.9\% & 9.9\% & 12.8\% & 9.4\% & 18.9\% & 4.0\% & 23.2\% & 11.3\% & 8.3\% \\
TM $<$0.6 & 0.3\% & 1.4\% & 3.8\% & 3.0\% & 6.2\% & 7.8\% & 5.6\% & 12.9\% & 2.2\% & 17.5\% & 5.0\% & 4.1\% \\
TM $<$0.5 & 0.1\% & 0.3\% & 2.7\% & 2.1\% & 4.2\% & 5.3\% & 3.6\% & 8.5\% & 1.4\% & 13.4\% & 2.4\% & 2.2\% \\
TM $<$0.4 & 0.1\% & 0.1\% & 2.1\% & 1.1\% & 2.9\% & 3.6\% & 2.5\% & 5.7\% & 1.1\% & 9.3\% & 1.4\% & 1.5\% \\
TM $<$0.3 & 0.0\% & 0.1\% & 1.8\% & 0.6\% & 1.9\% & 2.6\% & 1.6\% & 3.3\% & 0.8\% & 5.8\% & 1.0\% & 1.2\% \\
IDR-containing & 1.0\% & 1.3\% & 3.1\% & 0.5\% & 3.1\% & 3.1\% & 3.0\% & 3.9\% & 0.8\% & 23.0\% & 1.4\% & 1.9\% \\
Fold holdout & 0.9\% & 3.1\% & $-$ & 0.6\% & 1.0\% & 1.0\% & 0.6\% & 1.6\% & 0.1\% & 0.3\% & 3.3\% & 0.2\% \\
Superfamily holdout & 3.2\% & 10.5\% & 5.9\% & 2.0\% & 2.9\% & 3.3\% & 3.3\% & 3.1\% & 0.8\% & 1.6\% & 11.9\% & 1.1\% \\
New EC L3 & 0.1\% & 0.7\% & $-$ & $-$ & 0.2\% & 0.2\% & 0.0\% & 0.3\% & 0.1\% & 0.1\% & 0.5\% & 0.0\% \\
New EC L4 & 17.1\% & 21.9\% & $-$ & 7.5\% & 2.3\% & 2.4\% & 3.3\% & 1.9\% & 1.6\% & 1.2\% & 7.3\% & 2.9\% \\
New EC L1 & $-$ & $-$ & 2.6\% & $-$ & $-$ & $-$ & $-$ & $-$ & $-$ & $-$ & $-$ & $-$ \\
Long-tail EC L3 $\le$5 & 0.6\% & 4.0\% & 2.9\% & $-$ & 1.1\% & 0.8\% & 0.6\% & 1.0\% & 0.2\% & 0.1\% & 3.1\% & 0.4\% \\
Long-tail EC L3 $\le$10 & 1.5\% & 7.5\% & 3.2\% & $-$ & 1.6\% & 1.7\% & 1.9\% & 1.6\% & 0.4\% & 0.4\% & 6.9\% & 0.9\% \\
Long-tail EC L4 $\le$5 & 30.5\% & 59.7\% & 11.3\% & 22.9\% & 7.2\% & 7.7\% & 8.6\% & 8.0\% & 4.7\% & 2.7\% & 26.0\% & 8.8\% \\
Long-tail EC L4 $\le$10 & 43.2\% & 74.7\% & 17.0\% & 34.7\% & 9.9\% & 9.8\% & 13.1\% & 14.5\% & 6.6\% & 4.3\% & 33.3\% & 13.4\% \\
Long-tail (label-freq) & $-$ & $-$ & 8.4\% & 3.2\% & 13.3\% & 4.2\% & 5.3\% & $-$ & 1.9\% & $-$ & 2.4\% & 5.2\% \\
Long-tail bin $\le$50 & 0.1\% & 0.8\% & $-$ & $-$ & $-$ & $-$ & $-$ & 0.8\% & $-$ & $-$ & $-$ & $-$ \\
Long-tail bin $\le$100 & 2.7\% & 2.0\% & $-$ & $-$ & $-$ & $-$ & $-$ & 2.7\% & $-$ & $-$ & $-$ & $-$ \\
Combinatorial & $-$ & $-$ & $-$ & 1.1\% & 15.7\% & 8.4\% & 8.0\% & $-$ & $-$ & $-$ & $-$ & $-$ \\
\hline
\end{tabular}%
}
\end{table}

\subsection{Label Long-Tail Distribution}

Table~\ref{tab:label_longtail} quantifies the degree of class imbalance in POOR's classification and per-residue tasks. Label counts are computed on the training label space and match the class counts in Table~\ref{tab:task_overview}. The multi-label GO tasks are markedly skewed: the 20\% most frequent terms cover 77.9\%/82.6\%/68.8\% of GO-MF/CC/BP training label assignments, and their Zipf exponents $\alpha$ (estimated from $\log f \propto -\alpha \log r$) are shallow ($-1.28$/$-1.31$/$-1.00$), indicating heavy-tailed distributions. EC spans 260 level-3 classes with 7.7\% singleton labels and a steeper Zipf slope ($-1.60$); after re-splitting at the class--architecture--topology granularity, fold classification spans 1,163 classes with 14.0\% singletons, the heaviest singleton tail among the classification tasks. The per-residue task PPIS has 22.8\% positive (interface) residues in training, an imbalance of roughly 1:3.4 that reflects the biological rarity of interface residues and necessitates threshold-robust evaluation metrics (e.g., AUPR, MCC) rather than raw accuracy. Regression tasks (bottom panel) have approximately balanced, unimodal label distributions with comparable moments between train and test, indicating that label shift is not a confounding factor for these tasks.

\begin{table}[ht]
\centering
\small
\setlength{\tabcolsep}{5pt}
\caption{\textbf{Label long-tail distribution.} Label counts are computed on the training label space and match the class counts in Table~\ref{tab:task_overview}. Head 20\% coverage = proportion of samples covered by the 20\% most frequent labels. Tail 50\% coverage = proportion covered by the 50\% least frequent labels. Singletons = labels appearing exactly once in training. Zipf $\alpha$ estimated from rank--frequency plot.}
\label{tab:label_longtail}
\begin{tabular}{lccccc}
\hline
Task & \#Labels & Head 20\% & Tail 50\% & Singletons (\%) & Zipf $\alpha$ \\
\hline
EC & 260 & 75.4\% & 4.9\% & 7.7\% & $-1.596$ \\
GO-MF & 447 & 77.9\% & 7.0\% & 0.0\% & $-1.277$ \\
GO-CC & 264 & 82.6\% & 5.7\% & 0.0\% & $-1.308$ \\
GO-BP & 884 & 68.8\% & 11.9\% & 0.0\% & $-0.995$ \\
SSP & 9 & 53.6\% & 7.7\% & 0.0\% & $-1.763$ \\
Fold & 1,163 & 86.6\% & 3.8\% & 14.0\% & $-1.445$ \\
\hline
\multicolumn{6}{l}{\textbf{Binary task class imbalance}} \\ \hline
Task & \multicolumn{2}{c}{Train Pos\%} & \multicolumn{2}{c}{Test Pos\%} & Type \\
\hline
PPI & \multicolumn{2}{c}{50.0\%} & \multicolumn{2}{c}{50.0\%} & Pair-level \\
PPIS & \multicolumn{2}{c}{22.8\%} & \multicolumn{2}{c}{22.9\%} & Per-residue \\
\hline
\multicolumn{6}{l}{\textbf{Regression label distribution}} \\ \hline
Task & \multicolumn{2}{c}{Train Mean$\pm$Std} & \multicolumn{2}{c}{Test Mean$\pm$Std} & Range \\
\hline
LBA & \multicolumn{2}{c}{$6.26 \pm 1.97$} & \multicolumn{2}{c}{$6.11 \pm 1.80$} & $[0.40, 15.22]$ \\
Kcat & \multicolumn{2}{c}{$0.88 \pm 1.67$} & \multicolumn{2}{c}{$0.93 \pm 1.62$} & $[-6.00, 6.00]$ \\
pH & \multicolumn{2}{c}{$7.13 \pm 1.28$} & \multicolumn{2}{c}{$7.39 \pm 1.08$} & $[1.50, 12.50]$ \\
\hline
\end{tabular}
\end{table}

\subsection{Protein Structure Source Proportion}

Table~\ref{tab:structure_source} breaks down the origin of structural annotations in each split. Overall, 74.9\% of POOR samples are associated with experimentally determined structures (X-ray, NMR, cryo-EM) and 25.1\% with AlphaFold-predicted models. This balance is heavily task-dependent: the kcat and PPI tasks are almost entirely prediction-based (100\% and 96.5\% predicted in test, respectively), because their source databases (UniProt-based enzyme kinetics, PINDER interaction models) adopted AlphaFold as the reference structure. Conversely, fold classification (CATH), all GO/EC function tasks, LBA, LBS, PPIS, and SSP use exclusively or predominantly experimental structures from RCSB PDB and curated subsets (PDBbind, DIPS-PLUS). The pH task is a notable hybrid: its training and validation splits are 100\% AlphaFold-derived, but its test set is 93.0\% experimental, drawn from the manually curated Enzyme Optimum pH database. This structural provenance heterogeneity is important for interpreting benchmark results: performance drops on kcat/PPI may partly reflect model sensitivity to predicted-structure artifacts, whereas drops on CATH/LBA more directly indicate failures of generalization against biological novelty.

\begin{table}[ht]
\centering
\small
\setlength{\tabcolsep}{3pt}
\caption{\textbf{Experimental versus predicted structure proportion.} For each task and split, we report the number of samples and the percentage of experimentally determined structures (Exp) versus AlphaFold-predicted structures (Pred). PPI is evaluated at pair-level: a pair is predicted if either chain is predicted. BP=GO-BP, CC=GO-CC, MF=GO-MF.}
\label{tab:structure_source}
\begin{tabular}{l|cc|cc|cc|l}
\hline
 & \multicolumn{2}{c|}{Train} & \multicolumn{2}{c|}{Val} & \multicolumn{2}{c|}{Test} & \\
Task & N & Exp\% / Pred\% & N & Exp\% / Pred\% & N & Exp\% / Pred\% & Source \\
\hline
Kcat & 15,479 & 0.0 / 100.0 & 2,150 & 0.0 / 100.0 & 5,002 & 0.0 / 100.0 & AlphaFold v6 (UniProt) \\
pH & 7,794 & 0.0 / 100.0 & 866 & 0.0 / 100.0 & 2,955 & 93.0 / 7.0 & AF v6 + RCSB PDB \\
Fold (CATH) & 43,473 & 100.0 / 0.0 & 6,132 & 100.0 / 0.0 & 12,911 & 100.0 / 0.0 & RCSB PDB (CATH S95) \\
EC & 15,389 & 100.0 / 0.0 & 1,687 & 100.0 / 0.0 & 5,047 & 100.0 / 0.0 & RCSB PDB (SIFTS) \\
GO-BP & 15,232 & 100.0 / 0.0 & 1,742 & 100.0 / 0.0 & 5,142 & 100.0 / 0.0 & RCSB PDB (SIFTS) \\
GO-CC & 13,878 & 100.0 / 0.0 & 1,730 & 100.0 / 0.0 & 5,613 & 100.0 / 0.0 & RCSB PDB (SIFTS) \\
GO-MF & 18,179 & 100.0 / 0.0 & 2,084 & 100.0 / 0.0 & 5,609 & 100.0 / 0.0 & RCSB PDB (SIFTS) \\
LBA & 8,366 & 100.0 / 0.0 & 930 & 100.0 / 0.0 & 2,367 & 100.0 / 0.0 & PDBbind v2020.R1 \\
LBS & 71,093 & 100.0 / 0.0 & 7,938 & 100.0 / 0.0 & 17,225 & 100.0 / 0.0 & RCSB PDB local mirror \\
PPI & 58,968 & 10.7 / 89.3 & 8,394 & 4.8 / 95.2 & 16,264 & 3.5 / 96.5 & PINDER (pair-level) \\
PPIS & 6,043 & 100.0 / 0.0 & 672 & 100.0 / 0.0 & 1,980 & 100.0 / 0.0 & DIPS-PLUS (RCSB PDB) \\
SSP & 29,622 & 100.0 / 0.0 & 3,317 & 100.0 / 0.0 & 8,372 & 100.0 / 0.0 & RCSB PDB (X-ray/NMR/EM) \\
\hline
\multicolumn{8}{l}{\textbf{Aggregate}} \\ \hline
Category & \multicolumn{2}{c}{Samples} & \multicolumn{2}{c}{Proportion} & \multicolumn{2}{c}{} & \\
Experimental & \multicolumn{2}{c}{321,792} & \multicolumn{2}{c}{74.9\%} & \multicolumn{2}{c}{} & \\
Predicted & \multicolumn{2}{c}{107,853} & \multicolumn{2}{c}{25.1\%} & \multicolumn{2}{c}{} & \\
Total & \multicolumn{2}{c}{429,645} & \multicolumn{2}{c}{100.0\%} & \multicolumn{2}{c}{} & \\
\hline
\end{tabular}
\end{table}

\section{Training Configuration and Task-Specific Prediction Heads}
\label{app:training-configuration}

\paragraph{Pretrained protein language models.}
We evaluated three ESM2 variants (35M, 150M, and 650M parameters) and
SaProt-650M using the same adapter-tuning protocol.  The three ESM2 encoders contain 12, 30, and 33
Transformer layers, respectively, with residue embedding dimensions of 480,
640, and 1280.  SaProt-650M contains 33 Transformer layers with a hidden
dimension of 1280.  ESM2 received the amino-acid sequence as input, whereas
SaProt used structure-aware tokens obtained by pairing each amino acid with its
Foldseek 3Di state.  During downstream training, all pretrained backbone
parameters were frozen.  Residue representations were extracted under
gradient tracking disabled, cached, and used as fixed input features; therefore, these
runs did not perform full-model fine-tuning.  Although the command-line
configuration retains a PEFT-type field, it is inactive in adapter mode;
consequently, neither LoRA nor AdaLoRA was
applied in the reported experiments.

For every pretrained backbone, the residue embeddings were first projected to
480 dimensions and then passed through a randomly initialized six-layer
Transformer adapter.  Each adapter layer used 20 attention heads, a
1920-dimensional feed-forward sublayer, GELU activation, and dropout 0.1.  A
LayerNorm operation was applied to the adapter output.  Sequence-level tasks
used masked mean pooling over valid residue positions, followed by a linear
prediction head.  Residue-level tasks applied the linear head independently to
each valid residue.  For ligand-conditioned tasks, a 2048-bit radius-2 Morgan
fingerprint (ECFP4) was linearly projected to 480 dimensions and fused as an
additional token.  For protein--protein interaction prediction, the residue
representations of the two proteins were concatenated with a separator token,
processed jointly by the adapter, and mean-pooled before classification.

The adapter and task head were optimized with AdamW using a learning rate of
$10^{-4}$, $\beta_1=0.9$, $\beta_2=0.98$, $\epsilon=10^{-8}$, and zero weight
decay.  We used a step-wise cosine-annealing schedule over the maximum 50
epochs, bfloat16 training, and gradient-norm clipping at 1.0.  Validation was
performed after every epoch, and early stopping used a patience of five epochs.
For EC and GO prediction, checkpoints were selected by maximum validation
$F_{\max}$; for PPI prediction, they were selected by maximum validation AUROC;
all regression and residue-level tasks used minimum validation loss.  The
reported ESM2 and SaProt results aggregate five independently trained runs with
random seeds $\{2024,2025,2026,2027,2028\}$.

\begin{table*}[t]
\centering
\scriptsize
\setlength{\tabcolsep}{2pt}
\caption{Actual adapter-training batch configurations for the pretrained
backbones.  ``Embed batch'' denotes the batch size used to extract and cache
frozen backbone representations.  The maximum length counts protein residues.}
\label{tab:plm-training-config}
\begin{tabular}{llllrrr}
\hline
Backbone & Tasks & Input modality & Train batch & Embed batch & Max. length & Workers \\
\hline
ESM2-35M/150M/650M & EC, GO-BP/CC/MF & sequence & 4 & 2 & 1024 & 4 \\
ESM2-35M/150M/650M & PPIS & sequence & 4 & 2 & 1024 & 0 \\
SaProt-650M & EC, GO-BP/CC/MF & sequence+3Di & 64 & 4 & 1024 & 2--4 \\
SaProt-650M & PPIS & sequence+3Di & 4 & 2 & 1024 & 0 \\
All four backbones & $k_{\mathrm{cat}}$, affinity & model-specific+ECFP4 & 64 & 4 & 1024 & 2--4 \\
All four backbones & optimal pH & model-specific & 64 & 4 & 1024 & 2--4 \\
All four backbones & ligand-binding site & model-specific+ECFP4 & 2 & 1 & 1024 & 0 \\
ESM2-35M & PPI & sequence pair & 16 & 8 & 512 & 4 \\
ESM2-150M & PPI & sequence pair & 8 & 4 & 512 & 4 \\
ESM2-650M/SaProt-650M & PPI & model-specific pair & 4 & 2 & 512 & 4 \\
\hline
\end{tabular}
\end{table*}

\paragraph{GVP baseline trained from scratch.}
The GVP model was randomly initialized for every task and trained end-to-end;
no pretrained sequence or structure encoder was used.  Each protein structure
was represented as a residue graph constructed from backbone
$\{\mathrm{N},\mathrm{C}_{\alpha},\mathrm{C},\mathrm{O}\}$ coordinates with
the 30 nearest neighbors per residue.  Node scalar features contained a
128-dimensional learned amino-acid embedding and six backbone-dihedral
features.  Node vector features contained the virtual side-chain direction and
the forward and backward backbone orientations.  Edge scalar features consisted
of 16 radial-basis encodings of inter-residue distance and 16 positional
features, while the normalized inter-residue direction formed a single edge
vector channel.  These inputs were projected to node dimensions $(128,16)$ and
edge dimensions $(128,1)$ for scalar and vector channels, respectively, and
processed by three GVP message-passing layers with dropout 0.1.

For ordinary protein-level tasks, mean pooling over residue scalar states was
followed by LayerNorm, dropout 0.1, and a linear output layer.  Residue-level
tasks applied the same head at every residue.  For PPI, the two mean-pooled
protein representations $h_A$ and $h_B$ were combined using the symmetric
feature
\begin{equation}
\left[h_A+h_B,\;\lvert h_A-h_B\rvert,\;h_A\odot h_B\right],
\end{equation}
which was passed to the binary-classification head.  For ligand-conditioned
tasks, the 2048-bit ECFP4 fingerprint was transformed by a
Linear--GELU--LayerNorm block to 128 dimensions.  The resulting ligand vector
was concatenated either with the mean-pooled protein representation for
affinity and $k_{\mathrm{cat}}$ prediction or with every residue representation
for ligand-binding-site prediction.  Depending on the task head, the complete
GVP model contained approximately 0.775--1.038 million trainable parameters.

GVP was optimized in float32 with AdamW at a learning rate of $10^{-4}$ and a
weight decay of $10^{-5}$; no learning-rate scheduler was used.  Gradients were
clipped to a norm of 1.0.  The maximum protein length was 768 residues and the
maximum number of epochs was 50.  The EC and GO-BP tasks used a batch size of 8,
whereas all remaining tasks used a batch size of 2.  Except for GO-MF, training
used the training split only, checkpoint selection minimized validation loss,
and early stopping used a patience of five epochs with a minimum improvement of
$10^{-4}$.  For GO-MF, the training and validation splits were combined for
optimization, no separate validation set or early stopping was used, and the
lowest training-loss checkpoint over 50 epochs was retained.  The reported GVP
results use seed 2024.

\begin{table*}[t]
\centering
\scriptsize
\setlength{\tabcolsep}{3pt}
\caption{Task-specific heads and optimization objectives shared by the adapter
and GVP pipelines.  Spearman correlation is used to evaluate regression tasks
and to compute ProDPR, but it is not used as the training loss.}
\label{tab:task-heads}
\begin{tabular}{lllll}
\hline
Tasks & Prediction level & Output head & Training objective & Evaluation metric \\
\hline
EC, GO-BP/CC/MF & protein, multi-label & linear, $C$ logits & weighted BCE (adapter); BCE (GVP) & $F_{\max}$ \\
$k_{\mathrm{cat}}$, affinity, optimal pH & protein, scalar & linear, one output & MSE & Spearman $\rho$ \\
Ligand-binding site, PPIS & residue, binary & linear, two logits & cross-entropy & residue AUROC \\
PPI & protein pair, binary & linear, one logit & binary cross-entropy & AUROC \\
\hline
\end{tabular}
\end{table*}

For multi-label EC and GO tasks in the adapter pipeline, the binary
cross-entropy loss used a training-set-derived positive-class weight
$w_c=N_c^{-}/\max(N_c^{+},1)$, clipped to the interval $[1,100]$.  GVP used
unweighted binary cross-entropy for these tasks.  Except for the stated GVP
GO-MF configuration, model selection used the validation split before evaluating
the held-out test set.
Changing the regression component of ProDPR from MAE to Spearman correlation
affected only post-training evaluation; it did not alter the checkpoints,
training objectives, or optimization settings described above.

\end{document}